\pdfoutput=1
\documentclass[acmsmall,screen,nonacm]{acmart}
\usepackage{amsmath,amsthm,array}
\makeatletter
\theoremstyle{plain}
\@ifundefined{theorem}{\newtheorem{theorem}{Theorem}[section]}{}
\@ifundefined{lemma}{\newtheorem{lemma}[theorem]{Lemma}}{}
\@ifundefined{proposition}{\newtheorem{proposition}[theorem]{Proposition}}{}
\@ifundefined{corollary}{\newtheorem{corollary}[theorem]{Corollary}}{}
\theoremstyle{definition}
\@ifundefined{definition}{\newtheorem{definition}[theorem]{Definition}}{}
\@ifundefined{example}{\newtheorem{example}{Example}}{}
\makeatother
\newcommand{\E}{\mathbb{E}}
\newcommand{\Prob}{\mathbb{P}}
\newcommand{\ind}{\mathbf{1}}
\title[Bounding Causal Effects Under Minimal Assumptions]{Bounding Causal Effects Under Minimal Assumptions: A Tutorial}
\author{Vasant G. Honavar}\email{vuh14@psu.edu}\affiliation{\institution{The Pennsylvania State University}\department{Department of Informatics and Intelligent Systems; Artificial Intelligence Research Laboratory}\city{University Park}\state{Pennsylvania}\country{USA}}
\author{Naixin Zhang}\email{npz5100@psu.edu}\affiliation{\institution{The Pennsylvania State University}\department{Department of Informatics and Intelligent Systems; Artificial Intelligence Research Laboratory}\city{University Park}\state{Pennsylvania}\country{USA}}
\author{Zehao Liu}\email{zml5418@psu.edu}\affiliation{\institution{The Pennsylvania State University}\department{Department of Informatics and Intelligent Systems; Artificial Intelligence Research Laboratory}\city{University Park}\state{Pennsylvania}\country{USA}}
\begin{document}
\begin{abstract}
Randomized experiments identify an intervention's average effect, but experiments are often infeasible and the structural causal model is usually only partly known. This tutorial asks which causal effects remain possible given the observations and the assumptions an analyst is willing to make. We derive sharp bounds for binary, multilevel, and continuous treatments by constructing populations that reproduce the observed data. We show when restrictions from different sources jointly exclude effects that each source permits on its own, and why a mean effect can conceal substantial harm. We separate uncertainty about unobserved responses from sampling error and numerical approximation. Examples from policy evaluation, algorithmic fairness, and causal explanations of predictions show which decisions the evidence settles and which additional observations could change them.
\end{abstract}
\maketitle
\raggedbottom
\section{Introduction}\label{sec:open}

Causal inference asks how an outcome would change under an intervention. In the potential-outcomes formulation of \citet{rubin1974}, a treatment effect compares the outcomes the same unit would have under two specified treatments. The unit might be a patient, a server, or a query run from a specified machine state. A structural causal model specifies how each variable is generated. Following \citet{pearl2009}, we represent an intervention on treatment by replacing its usual assignment rule and leaving the other mechanisms in place. Whether the data identify the effect depends in part on how treatment was assigned. For example, a scheduler that sends harder queries to faster servers can confound a comparison of runtimes. An effect is \emph{point identified} if every model consistent with the observed distribution and the assumptions gives it the same value. When compatible models disagree, their range of answers tells us how tightly the effect can be bounded \citep{manski1990}.

\begin{example}[Choosing a news recommendation policy]\label{ex:news}
Suppose a news service gets 15 clicks per 100 impressions. Under a proposed policy, articles already tried in each context would contribute 12 expected clicks per 100. On eight impressions per 100, the policy would show an article never tried in that context, and such an article could earn anywhere from zero to eight clicks. The policy would then yield between 12 and 20 clicks per 100, so switching could cost three clicks or gain five. Both extremes are possible even with known click rates for every article the current policy sometimes shows. A service that needs six more clicks per 100 can rule out the switch. One that needs two has a reason to explore \citep{replay,defsupport}.

\end{example}

The two extreme populations would produce identical logs, however many impressions the service recorded. What would distinguish them is evidence on the excluded displays. In a lending audit the missing outcomes could be repayments under a common offer among applicants turned away. Even a randomized trial can identify both arm means while leaving open the fraction harmed, since each unit contributes an outcome in just one arm \citep{richardson2014,risk,chenlabels}.

\subsection{From missing responses to sharp bounds}
In the partial-identification literature, the object of inference is the set of effects compatible with evidence and maintained assumptions \citep{tamer2010,molinari,klinetamer}. Manski's starting point is to complete the unobserved outcomes in every way consistent with what was recorded and with known outcome limits \citep{manski1990}. Each candidate population must reproduce all treatment arms and data sources at once. Different populations may attain the two endpoints. Subtracting separate bounds on two policies can give too wide an interval if one policy's best case and the other's worst case require incompatible populations. This principle connects the elementary missing-outcome calculation to a linear program for a randomized invitation with imperfect uptake, a transport problem for the fraction of units with worse outcomes, and optimization over causal graphs.

The numerical examples use constructed populations unless we identify a study as the source of the data. We derive sharp bounds for binary, multilevel, and continuous interventions, then ask what additional evidence can narrow them. Throughout, we distinguish effects for a unit, mean effects, and fractions harmed. We show when combining restrictions sharpens an effect bound, how to prove a proposed endpoint is optimal, and how to tell whether a policy clears a decision threshold. Table~\ref{tab:reviews} compares the tutorial with related surveys. Bayesian inference on sets, measurement error, and interference lie outside our scope. We assume familiarity with potential outcomes and with basic linear programming. Companion code, provided as ancillary files with this arXiv version, reproduces every numerical example (Appendix~\ref{sec:appendix}).

\begin{table}[tb]
\caption{What related surveys cover and where to enter this tutorial for a complementary treatment.}\label{tab:reviews}
\centering\small
\begin{tabular}{@{}>{\raggedright\arraybackslash}p{.23\linewidth}>{\raggedright\arraybackslash}p{.31\linewidth}>{\raggedright\arraybackslash}p{.39\linewidth}@{}}\toprule
Source & Emphasis & Complement in this tutorial\\\midrule
\citet{richardson2014} & Biomedical designs and sensitivity analysis & Compare clinical attrition with selective labels and censored runs.\\
\citet{swanson} & Binary instrumental-variable assumptions & Use one set of response-type frequencies to reproduce both invitation arms and bound the ATE.\\
\citet{molinari,klinetamer} & Econometric identification and inference & Check whether even the smallest compatible policy gain meets the deployment threshold.\\
\citet{yao,wuiv} & Causal estimation in ML, including learned instrumental-variable methods & Construct models with identical observed distributions and different intervention effects.\\
\citet{frake} & Sensitivity analysis for applied researchers & Calculate how much trend variation would overturn a software rollout decision.\\
\bottomrule\end{tabular}
\end{table}

Sections~\ref{sec:id}--\ref{sec:doses} derive bounds by asking which responses a record reveals. Sections~\ref{sec:assumptions}--\ref{sec:iv} examine what restrictions on assignment, observation, and uptake add. Section~\ref{sec:worlds} turns to questions about two outcomes for the same unit, including harm and attribution. Section~\ref{sec:fusion} shows how a second data source can restrict those pairings and what can be learned when trial participants differ from the target population. Sections~\ref{sec:compute} and~\ref{sec:inference} distinguish uncertainty about the optimum of a numerical problem from uncertainty about the population that generated a sample. Section~\ref{sec:decision} compares policies on the units for which they prescribe different actions. Appendix~\ref{sec:software} gives open-source implementations.

\section{Causal targets, compatible populations, and sharpness}\label{sec:id}
A college can train a model to predict who will pass an exam from attendance records and prior grades. To ask how many more students would pass with tutoring, the college must specify who is eligible, what tutoring they would receive, and when they would take the exam.

\begin{figure}[tb]
\centering\includegraphics[width=.92\linewidth]{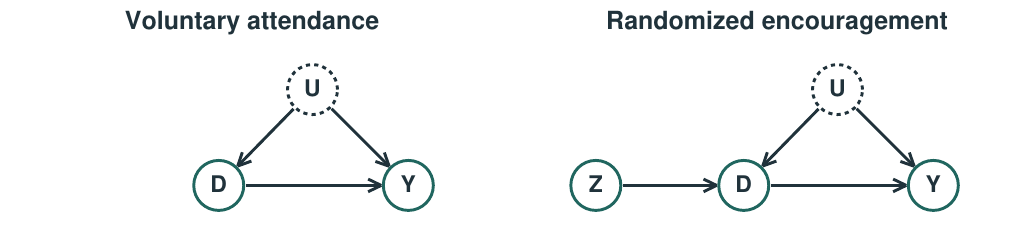}
\caption{Two studies of tutoring. Preparation $U$ may affect both attendance $D$ and exam results $Y$. A randomized invitation $Z$ provides a new source of variation in attendance if its effect on the exam operates through attendance.}\label{fig:designs}
\Description{Two directed graphs share U to D, U to Y, and D to Y. The second adds Z to D. No arrow links Z to U or directly to Y.}
\end{figure}

\begin{definition}[Potential outcome, consistency, and average treatment effect]\label{def:po}
Write $Y_i(d)$ for unit $i$'s outcome under an intervention setting treatment to $d$. The index $i$ identifies the unit whose response is measured. Treatment may be assigned at another level, as when a village is randomized and outcomes are recorded for its residents. Treatment versions grouped under $d$ must yield the same potential outcome, or the intervention must specify how versions are chosen. Under \emph{no interference}, $Y_i(\mathbf d)=Y_i(d_i)$ for any population assignment vector $\mathbf d$. \emph{Consistency} connects these responses to the observations: whenever $D_i=d$, the realized outcome equals $Y_i(d)$. For a binary treatment, the population average treatment effect (ATE) is $\tau=\E[Y(1)-Y(0)]$, averaging over the specified target population.
\end{definition}
A tutoring intervention must specify staffing if universal attendance would cut tutor time per student \citep[Chs.~1--3]{whatif}. In an acyclic structural causal model each variable satisfies $V_j=f_j(\mathrm{pa}_j,U_j)$, where $\mathrm{pa}_j$ are its direct causes and $U_j$ represents background influences. Setting $D=d$ replaces its equation by a constant, preserving the other mechanisms and the background distribution. The functions may be nonlinear, and the model may allow shared causes. Evaluating the modified system yields $Y(d)$ for the same background circumstances \citep{pearl}. Its population mean, also written $\E[Y\mid\mathrm{do}(D=d)]$, averages over the target population. The observed mean $\E[Y\mid D=d]$ averages over those who received $d$. In Figure~\ref{fig:designs}, differences in preparation can make these averages disagree.

\paragraph{Population conventions.}
An \emph{estimand} is a specified function of the target population's law, such as the mean outcome if all eligible units received a given intervention. Write $\Prob$ and $\E$ for probability and expectation in that population, $\ind\{A\}$ for the indicator of an event, and $X$ for features recorded before treatment. Potential outcomes and assignments are jointly defined random variables. Means are assumed finite wherever used. A stated range $[a,b]$ supplies known limits for all applicable potential outcomes, including the missing ones. The population results treat the observed distribution as known. Section~\ref{sec:inference} separately introduces a sampling design. These conventions impose neither random assignment nor a functional form for treatment response.

\begin{definition}[Exchangeability and positivity]\label{def:exchange}
Write $W\perp D\mid X$ if the conditional law of $W$ given $(D,X)$ equals its law given $X$, up to events of probability zero. For binary treatment, joint conditional exchangeability takes $W=(Y(0),Y(1))$. Conditional \emph{mean} exchangeability requires only $\E[Y(d)\mid D,X]=\E[Y(d)\mid X]$ for each $d$. Conditional positivity for comparing both arms means $0<e(X)<1$ with probability one in the target population, where $e(x)=\Prob(D=1\mid X=x)$ is the propensity score. A uniform overlap condition strengthens this to $\epsilon\le e(X)\le1-\epsilon$ for some $\epsilon>0$. Randomization can supply exchangeability by design. Positivity specifies which actions can occur at a given $x$.
\end{definition}
The baseline Manski bounds allow arbitrary treatment assignment, including assignment determined by the observed covariates. Later results invoke exchangeability or positivity where needed. Appendix~\ref{sec:assumption-index} lists the restrictions used in the main results.

\begin{definition}[Identified set]
Let $P$ denote the exact observed distribution and $\mathcal M$ the class of full causal laws allowed by the assumptions. The observation rule maps a law $F$ to an observable distribution $T(F)$, for example by retaining only $(D,Y(D))$. For a scalar target $\theta(F)$ define
\begin{equation}
 \mathcal F(P)=\{F\in\mathcal M:T(F)=P\},\qquad
 \mathcal I_\theta(P)=\{\theta(F):F\in\mathcal F(P)\}. \label{eq:set}
\end{equation}
\end{definition}
Full laws yielding the same observed distribution are \emph{observationally equivalent}. They might agree on recorded grades while disagreeing on the grades nonattendees would earn with tutoring. If the class is nonempty and all compatible laws agree on $\theta$, it is point identified. If they disagree but some logically possible values are excluded, it is partially identified. An empty feasible set means the assumptions conflict with the exact observations. Sampling error can produce apparent conflict in empirical inputs.

\begin{definition}[Sharp bounds and witnesses]\label{def:sharp}
For a nonempty compatible set $\mathcal F(P)$, the sharp lower and upper bounds are $L=\inf_{F\in\mathcal F(P)}\theta(F)$ and $U=\sup_{F\in\mathcal F(P)}\theta(F)$. An \emph{outer bound} is any set containing $\mathcal I_\theta(P)$. A \emph{witness} for a value $v$ is a law $F\in\mathcal F(P)$ with $\theta(F)=v$. A finite lower bound $L$ is sharp if, for every $\varepsilon>0$, some compatible effect is below $L+\varepsilon$. For a finite upper bound $U$ to be sharp, every $\varepsilon>0$ must admit a compatible effect above $U-\varepsilon$. An endpoint is attained if it has a witness.
\end{definition}
\begin{proposition}[Population containment]\label{prop:containment}
For every full law $F_0$ satisfying the assumptions, the interval calculated from its exact observed law $P=T(F_0)$ contains the true value of the specified target:
\[
 L(P)\le \theta(F_0)\le U(P).
\]
\end{proposition}
\begin{proof}
$F_0$ itself belongs to $\mathcal F(P)$, so its value lies between the infimum and supremum over that class. Any valid outer interval also contains it.
\end{proof}
A population ATE interval contains the mean effect. A unit's own effect can lie outside it (Section~\ref{sec:individual}). With empirical inputs $\widehat P$, the interval $[L(\widehat P),U(\widehat P)]$ can miss the population truth through sampling alone (Section~\ref{sec:inference}).

To prove an attained bound sharp, show both that every compatible law obeys it and that one law reaches equality. Compactness of a nonempty feasible set and continuity of the target guarantee attainment. For a linear target on a convex class, mixtures attain all intermediate values. Nonconvex classes can leave gaps. The identified set also gives no probabilities for its members; a prior on missing responses adds information.

\begin{lemma}[When can two marginal bounds be subtracted?]\label{lem:shared}
On a common nonempty class of compatible laws, let $u_f=\sup_F f(F)$ and $\ell_g=\inf_F g(F)$ for bounded targets $f,g$. The upper bound $u_f-\ell_g$ is sharp for $f-g$ precisely when a sequence of compatible laws approaches both extremes together. If the joint range is compact, one law must attain both. Reversing $f$ and $g$ gives the lower-endpoint criterion.
\end{lemma}
\begin{proof}
The gap $u_f-\ell_g-\sup_F(f(F)-g(F))$ is the infimum of $(u_f-f(F))+(g(F)-\ell_g)$. Both terms are nonnegative, so the infimum is zero exactly when both can tend to zero along the same sequence. Compactness then supplies a limiting pair in the joint range.
\end{proof}
In the unrestricted binary-treatment model the two missing arm means can vary independently. Section~\ref{sec:doses} shows how a shared dose-response curve can restrict their difference.

\section{Binary treatment and the missing potential outcome}\label{sec:manski}

Consider a binary intervention $D$, with observed outcome $Y=Y(D)$ and a target population in which $p=\Prob(D=1)$ lies strictly between zero and one. For now suppose the joint law of $(D,Y)$ is known. Write $m_d=\E[Y\mid D=d]$ for the observed mean in arm $d$. The two unknown quantities are $u=\E[Y(1)\mid D=0]$, the mean the untreated group would have under treatment, and $v=\E[Y(0)\mid D=1]$, the mean the treated group would have without treatment. Splitting each potential-outcome mean by realized treatment gives
\begin{equation}
 \tau=p(m_1-v)+(1-p)(u-m_0). \label{eq:decompose}
\end{equation}
The observed gap $m_1-m_0$ compares two groups. Equation~\eqref{eq:decompose} compares two interventions within each group and weights the groups by their prevalence.

\begin{theorem}[Sharp binary-treatment bounds]\label{thm:manski}
Suppose $D\in\{0,1\}$, $0<p<1$, and $Y=Y(D)$ is observed for every unit. Allow every joint law of $(D,Y(0),Y(1))$ that reproduces the observed law and respects known attainable limits $a\le Y(d)\le b$ for $d=0,1$. The identified set for the population ATE is $[L,U]$, where
\begin{align}
 L&=p(m_1-b)+(1-p)(a-m_0),\nonumber\\
 U&=p(m_1-a)+(1-p)(b-m_0). \label{eq:bounds}
\end{align}
\end{theorem}
\begin{proof}
Equation~\eqref{eq:decompose} is increasing in $u$ and decreasing in $v$, with $u,v\in[a,b]$. This proves the two inequalities. To attain them, preserve every observed outcome. Complete the untreated group's missing outcomes with $a$ and the treated group's missing outcomes with $b$ to attain $L$. Reverse these assignments to attain $U$. A mixture of the two completed population laws preserves the observed distribution and attains any intermediate mean effect. (In a finite cohort with binary outcomes, attainable averages lie on the corresponding count grid.)
\end{proof}

The requirement $0<p<1$ lets us write both conditional means. For an empty arm use the joint contributions in Section~\ref{sec:doses}; its unobserved potential mean can span $[a,b]$.

The interval has width $U-L=b-a$ regardless of the treatment fraction. For binary outcomes the logical ATE range is $[-1,1]$, of width two. Observing treatment and outcome locates a width-one interval \emph{inside} that range. The interval always contains zero. One compatible population gives each unit the same outcome under both treatments. The term \emph{no-assumptions bounds} means there are no further restrictions on selection or on missing responses. If outcomes are unbounded and missing means unrestricted, this argument supplies no finite two-sided bound. Using the smallest and largest observed wages as population support would introduce an additional assumption.

For binary outcomes define $q=\Prob(D=1,Y=1)+\Prob(D=0,Y=0)$. A treated success or an untreated failure is compatible with individual benefit. The complementary cells are compatible with harm. Thus
\begin{equation}
 [L,U]=[q-1,q]. \label{eq:q}
\end{equation}

\begin{example}[Voluntary tutoring and the pass rate]\label{ex:tutor}
Suppose 40 of 100 eligible students attend a tutoring program and 28 pass, while 24 of the 60 remaining students pass. Treat these constructed proportions as the population law for now. Table~\ref{tab:tutor} gives the observations. At the upper endpoint the 28 treated successes and 36 untreated failures benefit, and everyone else earns the same result either way. At the lower endpoint the 12 treated failures and 24 untreated successes lose a pass, and nobody benefits. Thus $q=(28+36)/100=0.64$ and $\tau\in[-0.36,0.64]$. Appendix~\ref{sec:appendix} gives the two entire populations producing these extremes.
\end{example}

\begin{table}[htbp]
\centering
\caption{Voluntary tutoring and examination results. Every student's actual outcome is recorded.}\label{tab:tutor}
\begin{tabular}{lrrrr}
\toprule Decision & Passed & Failed & Total & Pass rate\\
\midrule Attended & 28 & 12 & 40 & 70\%\\
Did not attend & 24 & 36 & 60 & 40\%\\ \bottomrule
\end{tabular}
\end{table}
For attendees the target is $m_1-v\in[-0.30,0.70]$. One possible completion gives 30 of the 60 nonattendees a pass with tutoring and 20 of the 40 attendees a pass without it. Then universal tutoring yields 58 passes and no tutoring yields 44. The ATE is $0.14$ and the attendee effect is $0.70-0.50=0.20$. Each falls inside the interval for its own target.

\subsection{Effects for a specified unit}\label{sec:individual}
For a specified unit $i$, the target is $\delta_i=Y_i(1)-Y_i(0)$. Assume consistency, no interference, a fully recorded factual outcome $y$, and unrestricted missing responses in a known attainable set $\mathcal Y$. For example, the tutoring record tells us whether this student actually passed. It leaves their result under the other option unobserved.

\begin{proposition}[Sharp set for a unit-level effect]\label{prop:individual}
Given the unit's record, the feasible values are
\[
 \mathcal I_i=
 \begin{cases}
 \{y-z:z\in\mathcal Y\}, & D_i=1,\\
 \{z-y:z\in\mathcal Y\}, & D_i=0 .
 \end{cases}
\]
For $\mathcal Y=[a,b]$, these sets are $[y-b,y-a]$ and $[a-y,b-y]$, respectively. For $\mathcal Y=\{0,1\}$ the sets are discrete.
\end{proposition}
\begin{proof}
One coordinate of the contrast equals $y$ by consistency. Each admissible value $z$ for the other coordinate gives exactly the displayed difference. Assigning that $z$ to this unit changes no recorded outcome, so every listed value is attainable.
\end{proof}
\begin{example}[A change of plan for one query]\label{ex:unit}
A query takes 6 seconds under plan 1. If under plan 0 it could take any time from 2 to 10 seconds, the change in runtime (plan 1 minus plan 0) ranges from $-4$ to $4$ seconds. Negative values mean that plan 1 is faster.
\end{example}

In Example~\ref{ex:tutor}, a treated success may have benefited or earned the same result either way. A treated failure may have been harmed or had no change. Since missing outcomes can be chosen independently for each student, averaging individual minima or maxima gives the cohort endpoints $-0.36$ and $0.64$. A unit's own effect can still be $-1$ or $+1$. Monotone response restricts each feasible set to nonnegative effects, identifying zero for a treated failure or an untreated success. A subgroup mean averages over all units with the specified covariates; it generally leaves open the effects of its members.

\subsection{Response types and linear constraints}

Both extreme tutoring populations yield the same $\Prob(Y\mid D)$ and the same expected test loss for any fixed predictor of the observed result. Yet their average causal effects differ by one. The missing responses can also be searched directly, as a linear program.

For binary outcomes, each student has a latent \emph{response type} $(i,j)=(Y(0),Y(1))$. In the order $(0,0),(0,1),(1,0),(1,1)$ the four types always fail, benefit, are harmed, or always pass. Let $w_{dij}=\Prob(D=d,Y(0)=i,Y(1)=j)$. There are eight unknown nonnegative masses. For each observed cell $(d,y)$ the masses of compatible types must sum to its probability:
\begin{equation}
 \sum_{i,j}\ind\{(1-d)i+dj=y\}w_{dij}=\Prob(D=d,Y=y).
 \label{eq:lp}
\end{equation}
For the 36 students who failed without tutoring, $w_{0,0,0}+w_{0,0,1}=0.36$. Minimize and maximize $\sum_{dij}(j-i)w_{dij}$ over nonnegative masses satisfying \eqref{eq:lp}; the four equations imply normalization. Every feasible vector is a full population reproducing the observed cells, and every compatible population supplies such a vector. Thus the LP has the sharp endpoints $-0.36$ and $0.64$. Linearity here concerns the unknown probabilities. Individual treatment responses remain unrestricted.

The same feasible populations can answer another question. The fraction helped, $B=\Prob(Y(0)=0,Y(1)=1)$, is $\sum_d w_{d,0,1}$. If $H$ is the fraction harmed, $\tau=B-H$. The same observations give $B\in[0,0.64]$. Its upper endpoint permits 64 beneficiaries per 100 students. The lower endpoint permits none. In a randomized study with complete follow-up, both arm means would be known. Whether that identifies the fraction helped depends on what the means tell us about the pairing of responses (Section~\ref{sec:worlds}). Under MTR the harmed type is absent, so $B=\tau$.

\section{Multilevel, continuous, and sequential interventions}\label{sec:doses}

The support of the \emph{treatment} determines how many factual observations bear directly on a proposed intervention. The support of the \emph{outcome} determines which values can be assigned to an unobserved response. For example, a proportion has known limits even when it can vary continuously. A server log can contain thousands of power settings near a target cap and no record at precisely that cap.

\subsection{Several treatment options}
Let $D\in\{0,\ldots,K-1\}$ index alternatives, which need not be ordered. Let $Y(k)\in[a,b]$, $p_k=\Prob(D=k)$, and $s_k=\E[Y\ind\{D=k\}]$. Using a joint contribution $s_k$ avoids dividing by an empty arm. Consistency reveals the response at the chosen level. Splitting the population according to whether it took level $k$ gives
\[
   \mu_k=\E[Y(k)]=s_k+\E[Y(k)\ind\{D\ne k\}].
\]
The missing contribution lies between $(1-p_k)a$ and $(1-p_k)b$. Choose $a$ or $b$ for each missing coordinate to attain these limits. All coordinates can be completed at once, since an unrestricted response vector imposes no relation between its components. Writing $\ell_k=s_k+(1-p_k)a$ and $h_k=s_k+(1-p_k)b$, the identified set for the vector of means is the Cartesian product $\prod_k[\ell_k,h_k]$. One construction realizing an arbitrary point chooses an appropriate mixture of $a$ and $b$ for each missing coordinate. It preserves the complete factual law, including variation of $Y$ within each arm.

\paragraph{Pairwise contrasts and policies.}
\begin{corollary}[Two levels in a multilevel population]
Under consistency, known outcome limits $[a,b]$, and unrestricted joint responses and assignment for the $K$ alternatives, the sharp interval for $\mu_j-\mu_k$, $j\ne k$, is
\begin{equation}
 [\ell_j-h_k,\ h_j-\ell_k], \qquad
 \text{width}=(2-p_j-p_k)(b-a).\label{eq:multi}
\end{equation}
\end{corollary}
Units assigned a third treatment supply no observations under $j$ or $k$. Dropping them changes the target population. For a fixed mixture of options with probabilities $\pi_k$ assigned independently of the unit's responses, the value is $\sum_k\pi_k\mu_k$. For a contrast of two mixtures set $c_k=\pi_k-\pi'_k$. The lower bound sums $c_k\ell_k$ for positive $c_k$ and $c_kh_k$ for negative $c_k$. Reversing the choices gives the upper bound. Both endpoints are attainable because the same population can realize all of these coordinate choices. Several pairwise contrasts, however, must satisfy identities such as $\tau_{20}=\tau_{21}+\tau_{10}$. Treating their endpoint estimates as three independent intervals discards that restriction.

\begin{example}[Choosing an inference budget for a language model]\label{ex:budget}
For a fixed model, compare three inference budgets on the same population of prompts. Score an answer one if it is correct before a fixed deadline and zero otherwise. Hard prompts may receive more compute in the log. In a constructed example the three budget levels have shares $(0.5,0.3,0.2)$ and success rates $(0.4,0.6,0.8)$. The observable contributions are $(0.20,0.18,0.16)$. Comparing the highest intensity with the lowest gives $[0.16-0.70,\ 0.96-0.20]=[-0.54,0.76]$. The middle-budget prompts supply neither endpoint response. Even if more compute improved accuracy on completed answers, missing the deadline could still lower the score. An ordering of budgets alone gives no ordering of outcomes.
\end{example}

\paragraph{What ordering contributes.}
Calling the doses low, medium, and high narrows the bounds only with a further assumption. For example, suppose $Y(j)\ge Y(k)$ whenever $j>k$ \citep{manski1997}. For a target level $k$, a unit observed below $k$ must have $Y(k)\ge Y$, while one observed above $k$ must have $Y(k)\le Y$. Thus
\[
 \E[Y\ind\{D\le k\}+a\ind\{D>k\}]\ \le\ \mu_k\ \le\
 \E[Y\ind\{D\ge k\}+b\ind\{D<k\}].
\]
To attain the lower curve, set every response below the realized dose to $a$ and every response at or above it to $Y$. For the upper curve set responses through the realized dose to $Y$ and later ones to $b$. Both curves respect the order for every unit. Subtracting opposite bands at two doses may now be conservative because both responses belong to one ordered trajectory. For $j>k$, the constant trajectory attains a contrast of zero. The largest admissible individual increase is $b-Y$ if $D\le k$, $b-a$ if $k<D<j$, and $Y-a$ if $D\ge j$. A nondecreasing step function through the factual observation attains each maximum. Averaging gives the sharp upper effect directly.

\subsection{A continuum of doses}
Let $D$ take values in an interval and write $\mu(t)=\E[Y(t)]$. Allow otherwise unrestricted assignment and jointly measurable responses $(t,\omega)\mapsto Y(t,\omega)$ on a population with units indexed by $\omega$. Retain consistency and $a\le Y(t)\le b$. If $\Prob(D=t)=0$, the observed distribution fixes no factual outcomes at exactly $t$ with positive population probability. To construct two compatible populations, keep every factual value and set each missing response at $t$ to $a$ in one completion and to $b$ in the other. Modifying measurable curves at a fixed point preserves measurability. Hence $\mu(t)\in[a,b]$ sharply. At two distinct non-atomic doses $s,t$, $\mu(t)-\mu(s)\in[a-b,b-a]$ sharply. If $D$ has an atom, for example at zero exposure, the single-level formula above applies with $p_t=\Prob(D=t)$. Grouping doses into a bin leaves a practical question unanswered. Which dose would the intervention assign within that bin? A policy can specify a distribution of doses within the bin.

\paragraph{What makes a nearby observation informative?}
Suppose the potential outcome is real-valued in $[a,b]$ and there is a known constant $\kappa\ge0$ such that almost every unit's response curve satisfies $|Y(t)-Y(s)|\le \kappa|t-s|$ at all doses. $\kappa$ has units of outcome change per unit of dose. This is a restriction on each unit's response, considerably stronger than smoothness of the population mean. A nonconstant binary-valued curve on a connected dose interval cannot satisfy this condition. An application to binary outcomes would need a different premise, for example one about mean responses. Given the anchor $(D,Y)$ define
\begin{equation}
 l(t)=\max\{a,Y-\kappa|t-D|\},\qquad
 h(t)=\min\{b,Y+\kappa|t-D|\}.\label{eq:cones}
\end{equation}
Every admissible response lies between these two curves by the Lipschitz inequality and the outcome limits. Each envelope is itself a bounded $\kappa$-Lipschitz curve passing through $(D,Y)$. Choosing the lower curve for every unit, or the upper curve for every unit, proves that $[\E l(t),\E h(t)]$ is sharp. Choosing the lower curve for everyone attains the lower mean at every dose at once. Choosing the upper curve does the same for the upper mean.

\begin{theorem}[Sharp effect of changing a continuous dose]\label{thm:dose}
Allow every real-valued response curve in $[a,b]$ that passes through the observed $(D,Y)$ and obeys the same known Lipschitz bound $\kappa$ on the dose interval. Leave assignment unrestricted. Two evaluations of one curve must then differ by at most $\kappa_{st}=\kappa|t-s|$. Intersect that constraint with the two anchor intervals to obtain
\begin{equation}
 \E\max\{-\kappa_{st},l(t)-h(s)\}
 \ \le\ \mu(t)-\mu(s)\ \le\
 \E\min\{\kappa_{st},h(t)-l(s)\}.\label{eq:conediff}
\end{equation}
\end{theorem}
\begin{proof}
The attainable differences between two numbers in the anchor intervals fill $[l(t)-h(s),h(t)-l(s)]$. Every difference in this interval with magnitude at most $\kappa_{st}$ admits a pair of values consistent with all three pairwise Lipschitz inequalities, including the anchor. Sort the three doses, interpolate linearly between their assigned values and continue constantly beyond the outer doses. This yields a bounded admissible curve; coincident doses must receive identical values. For either extreme difference $v$, choose $Y(s)=\max\{l(s),l(t)-v\}$ and $Y(t)=Y(s)+v$. These measurable choices belong to both intervals by construction. Interpolating with the factual anchor therefore attains the stated expectation. Mixing the two population laws attains intermediate contrasts. \end{proof}
The construction also shows how to bound contrasts involving several doses: use one variable per dose per unit and constrain all pairs that must lie on the same curve.

\begin{figure}[tb]
\centering\includegraphics[width=\linewidth]{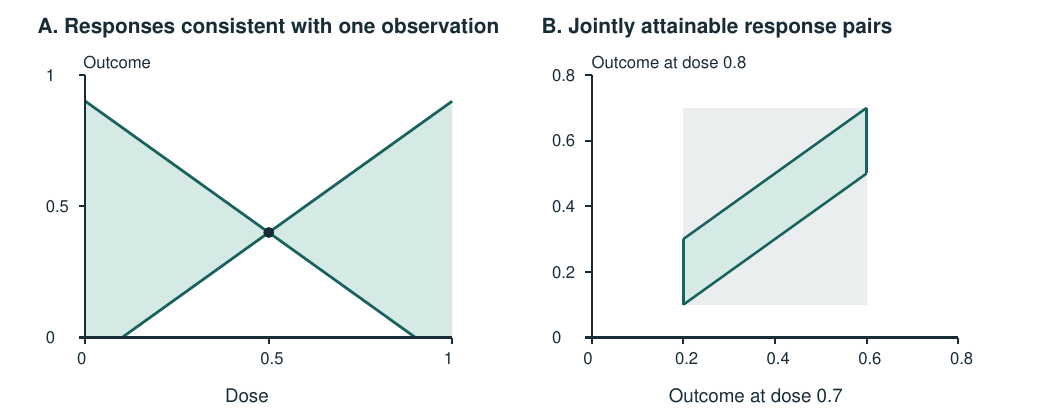}
\caption{An observed response of $0.4$ at dose $0.5$ anchors a curve with slope magnitude bounded by one. In A, shading gives the pointwise range for each dose. In B, the full rectangle allows any pair of marginally admissible responses at doses $0.7$ and $0.8$. Only the darker diagonal band satisfies the shared slope constraint.}\label{fig:dose}
\Description{A pinched range touches the observed anchor. A second panel shows the admissible pairs as a narrow diagonal band inside a larger rectangle.}
\end{figure}

\begin{example}[Changing a server's power cap]\label{ex:power}
For a fixed workload and initial server state, express the power cap as a fraction of rated power and throughput as a fraction of a known physical maximum. In this illustration assume the unit-specific slope limit is one in these units. Take a record with $D=0.5$, $Y=0.4$, range $[0,1]$, and $\kappa=1$. At $s=0.7$ and $t=0.8$ the marginal intervals are $[0.2,0.6]$ and $[0.1,0.7]$. Marginal subtraction permits a difference of $0.5$. The greatest change between these two doses is actually $0.1$, attainable by an increasing line on that segment.
\end{example}
Figure~\ref{fig:dose} shows which pairs survive the slope restriction.
Choosing a plausible slope limit requires knowing how quickly the outcome could change per unit of dose. The observed responses alone do not supply that limit.

\paragraph{Assignment restrictions answer a different question.}
Suppose instead that $Y(t)=g(t,U)$ for a bounded jointly measurable $g$, with $U\perp D$ and $Y=g(D,U)$. Independence gives $\E[Y\mid D=t]=\mu(t)$ for $P_D$-almost every $t$, where $P_D$ is the dose law. A point with zero dose probability may be changed without affecting the observed law. Continuity of $\mu$ near $t_0$ and positive dose probability in every neighborhood of $t_0$ determine its value by limits. For a policy drawing a dose independently of $U$ from $G$, the mean $\int\mu(t)\,dG(t)$ is identified if $G$ gives zero mass to every $P_D$-null set. In observational data, \citet{frauen,baitairian} instead bound selection through the assignment density. This constrains who receives a dose; $\kappa$ constrains how a given unit responds to it.

\subsection{Static and adaptive treatment regimes}\label{sec:regimes}
A single decision fixes an action. A treatment regime fixes what to do at each decision time, possibly in response to measurements produced by earlier actions. A record reveals the terminal outcome of the regime when its entire sequence of decisions agrees with the prescribed sequence.
For a treatment given over several visits, the intervention specifies a sequence of actions \citep{robins1986}. Fix a static regime $\bar d=(d_1,\ldots,d_T)$ for discrete treatments, let $I_{\bar d}$ indicate that the realized history matches every component, and suppose $Y$ is defined and observed for everyone. Consistency fixes the regime outcome for adherers. The remaining outcomes lie in $[a,b]$. Consequently
\begin{equation}
 \E[I_{\bar d}Y]+a\Prob(I_{\bar d}=0)
 \ \le\ \E[Y(\bar d)]\ \le\
 \E[I_{\bar d}Y]+b\Prob(I_{\bar d}=0).\label{eq:regime}
\end{equation}
In an unrestricted potential-response model, set each nonadherer's unobserved terminal outcome for this history to either limit. This preserves all factual covariates and outcomes and attains both endpoints. Its width $(b-a)\{1-\Prob(I_{\bar d}=1)\}$ explains why weak-assumption bounds for sustained strategies often widen as follow-up lengthens \citep{diemer}.

At visit $t$ let $H_t$ contain the baseline information, previous actions, and covariates observed before the next action. A deterministic dynamic strategy $g=(g_1,\ldots,g_T)$ assigns $g_t(H_t)$ at each visit. Assume future actions cannot affect earlier histories, and that matching the assigned actions through a visit reproduces the regime history up to that visit. For a factual adherer, substitution visit by visit then gives the same terminal outcome under the regime. Equation~\eqref{eq:regime} then holds with $I_g$, the indicator that the realized actions follow $g$ at every visit, in place of $I_{\bar d}$. Point identification by sequential adjustment also requires positive probability for the prescribed action at every history reached by the regime. Sequential exchangeability requires each actual action to be independent of the relevant future potential responses given the observed history among units following the regime to that point. Equation~\eqref{eq:regime} permits unrestricted selection at each visit. If two dynamic strategies prescribe identical actions throughout a unit's history, that unit has the same outcome under both strategies. Separately subtracting marginal bounds can lose that equality.

\begin{example}[Two opportunities to offer reading support]\label{ex:sequence}
A school wants the year-end pass rate under a rule that offers reading support in the first term and continues it only for students below a specified midyear score. In a constructed cohort, 60 of 100 students received the prescribed action at both decisions and 42 of them passed. Of the other 40, some missed the initial offer. Their recorded midyear scores need not equal the scores they would have earned under that offer. The 42 observed passes among adherers contribute $0.42$ to the regime mean. Assigning all 40 unobserved regime outcomes zero or one gives sharp limits $[0.42,0.82]$ under consistency and unrestricted completions. Simply classifying students by their observed midyear score after a different first-term action can put them on the wrong treatment path.
\end{example}

A restriction on hidden selection at one visit must be compatible with those at other visits, including the covariate histories generated by earlier actions. Optimizing each visit separately can combine histories that no unit could experience. \citet{tanseq} distinguishes restrictions on future outcomes from restrictions on the joint law of future outcomes and covariates; the distinction determines when the resulting bounds are sharp.

\section{Restrictions on response and selection}\label{sec:assumptions}

Tutoring might take time away from studying alone. Better-prepared students might also be more likely to attend. The first possibility concerns what tutoring does to a student. The second concerns who attends. Table~\ref{tab:assumptions} shows how assumptions about each change the bounds for the same 100 students.
\begin{table}[htbp]
\centering
\caption{Sharp population ATE intervals for the tutoring example.}\label{tab:assumptions}
\begin{tabular}{lrr}\toprule
Additional restriction & Lower endpoint & Upper endpoint\\\midrule
Unrestricted selection and response & $-0.36$ & $0.64$\\
Monotone treatment response (MTR) & $0$ & $0.64$\\
Positive monotone treatment selection (MTS) & $-0.36$ & $0.30$\\
Both MTR and positive MTS & $0$ & $0.30$\\\bottomrule
\end{tabular}
\end{table}

\begin{definition}[Monotone response and monotone selection]\label{def:monotone}
For binary treatment, increasing \emph{monotone treatment response} (MTR) means $Y(1)\ge Y(0)$ almost surely \citep{manski1997}. Positive \emph{monotone treatment selection} (MTS) means $\E[Y(d)\mid D=1]\ge\E[Y(d)\mid D=0]$ for both $d=0,1$, when both groups exist \citep{manskipepper}. MTR compares two responses for the same unit. MTS compares the means of two groups under the same intervention.
\end{definition}
\subsection{Combining restrictions on the same effect}\label{sec:combine}
Suppose two studies, or two substantive assumptions, give intervals $[L_1,U_1]$ and $[L_2,U_2]$ for the same population effect. Both sources must refer to the same target, interventions, outcome, and time horizon, or be linked to them by explicit transport assumptions. If both restrictions hold, the effect must lie in $[\max(L_1,L_2),\min(U_1,U_2)]$. An empty intersection rules out their conjunction at the exact population law. A nonempty intersection can still include effects with no joint explanation.

To see why, let $\mathcal F_j$ be the full laws compatible with restriction or source $j$ and let $\theta(\mathcal F_j)=\{\theta(F):F\in\mathcal F_j\}$. A law satisfying both requirements has its effect in both sets. Consequently
\[
 \theta(\mathcal F_1\cap\mathcal F_2)\ \subseteq\
 \theta(\mathcal F_1)\cap\theta(\mathcal F_2).
\]
The left side enforces both requirements on one law. On the right, a different law may explain the same effect under each requirement. To claim a sharp attained endpoint after intersection, exhibit a law satisfying both there. Example~\ref{ex:invite} applies this principle to IV and outcome restrictions. For estimated intervals, joint coverage matters too (Section~\ref{sec:inference}).

\begin{example}[When intersecting two tutoring bounds is sharp]\label{ex:both}
In Example~\ref{ex:tutor}, MTR alone gives $[0,0.64]$. Giving every student the same outcome either way attains zero; the original upper completion already obeys MTR. Positive MTS alone gives $[-0.36,0.30]$: in \eqref{eq:decompose}, $u\le m_1$ and $v\ge m_0$. The original lower completion remains feasible, and $u=m_1,\ v=m_0$ attains $m_1-m_0$. The intersection $[0,0.30]$ improves both intervals. At zero, the no-effect completion also satisfies MTS since attendees have the higher pass rate. At the upper end, assign 40\% always-pass, 30\% benefit, and 30\% always-fail types within each attendance group. This realizes both observed rates and both restrictions. Mixtures fill the interval. If instead $m_1<m_0$, the two assumptions would conflict: MTR and MTS together require $m_1\ge v\ge m_0$.
\end{example}

\begin{example}[Two audits of an AI-assisted code review]\label{ex:audits}
Suppose half of review cases use an AI assistant. Each case contains a known defect, and half the defects are found in each arm within a fixed review period. Let $u$ be the detection rate that unaided cases would have with assistance, and $v$ the rate that assisted cases would have without it. Equation~\eqref{eq:decompose} reduces to $\tau=(u-v)/2$. Suppose a separate audit in each group establishes a population bound for its missing rate under the same protocol: $u\in[0.4,0.6]$ and $v\in[0.4,0.6]$. With either audit alone the other rate is unrestricted, giving the same ATE interval $[-0.30,0.30]$. Intersecting those two ATE intervals gains nothing. Enforcing both audit results gives $[-0.10,0.10]$. The extremes $(u,v)=(0.4,0.6)$ and $(0.6,0.4)$ can each be realized by completing the missing binary outcomes in the two disjoint groups. Thus a gain of 20 detections per 100 cases fits each audit in isolation but is impossible given both. The audit limits here are stipulated population information; an empirical audit would also require a sampling analysis.
\end{example}

\subsection{Sensitivity to differences in potential means}
Define the two selection advantages as $s_1=m_1-u$ and $s_0=v-m_0$. Equation~\eqref{eq:decompose} becomes
\[
 \tau=(m_1-m_0)-(1-p)s_1-p s_0 .
\]
Suppose the advantage under either intervention is at most $\delta$ probability points, so $0\le s_d\le\delta$. With binary outcomes the sharp lower endpoint is
\[
 m_1-m_0-(1-p)\min(\delta,m_1)-p\min(\delta,1-m_0).
\]
The upper endpoint remains $m_1-m_0$. These endpoints are attainable: set $u=m_1-s_1$ and $v=m_0+s_0$ to the two allowed extremes independently in the disjoint attendance groups, using Bernoulli completions with those means. A ten-point cap gives $[0.20,0.30]$, and a twenty-point cap gives $[0.10,0.30]$. These are effects of tutoring everyone versus tutoring nobody. The college can count on ten additional passes per 100 as long as it can defend a cap of twenty points or less. A larger selection advantage could explain more of the observed gap. With overlap, an analyst can benchmark $s_d$ against the difference in average predicted pass rates between attendance groups, using the same baseline predictors and the same arm-$d$ regression for both groups. That observed contrast equals $s_d$ under conditional mean exchangeability. Otherwise, the contrast tells us how far apart the groups are on recorded predictors. The analyst must still judge how much further they might differ in unmeasured preparation.

Manski's \emph{law of decreasing credibility} holds that the credibility of an inference falls as the strength of its assumptions rises \citep{manski2007}. The analyst can therefore ask which conclusions survive weaker premises. An additional restriction can only shrink the set of compatible laws. Its credibility depends on the design: random assignment can justify independence where voluntary participation would leave it doubtful.

\subsection{Covariate adjustment and overlap}
With baseline covariates $X$ and common \emph{outcome} limits $[a,b]$ in all strata, applying \eqref{eq:bounds} in every stratum and averaging over $X$ gives the original endpoints. For example, $\E[p(X)m_1(X)]=\E[DY]$, where $p(x)$ is the treated fraction and $m_d(x)$ the arm mean at $x$. The other terms reduce in the same way. Where an arm is absent, the corresponding observed joint contribution is zero. Merely forming more strata supplies no missing outcomes. Covariate-specific support limits or credible within-stratum restrictions can supply additional information. Under conditional mean exchangeability $\E[Y(d)\mid D,X]=\E[Y(d)\mid X]$, overlap, and consistency, the ATE is identified by $\E[m_1(X)-m_0(X)]$. A prediction model can estimate these regressions. Its validation score on observed outcomes cannot establish exchangeability.

Instrumental-variable endpoints can be maxima or minima of several terms. Different terms can bind in different strata, so imposing the restrictions before averaging can tighten the bound \citep{levis}. A sharp population endpoint also requires one full law realizing the stratum-specific choices together \citep{jonzon}.

\subsection{Sensitivity to treatment assignment odds}
An admissions officer might know how much an unrecorded qualification influences enrollment while knowing little about its effect on exam scores. A sensitivity model can express that judgment in terms of the odds of attending. Suppose a latent variable $U$ gives $(Y(0),Y(1))\perp D\mid(X,U)$, and both treatment arms have positive probability given $(X,U)$. Write $e(x)=\Prob(D=1\mid X=x)$ and $e(x,u)=\Prob(D=1\mid X=x,U=u)$. One marginal sensitivity model bounds the departure from the observed assignment odds:
\[
   \Lambda^{-1}\le
   \frac{e(x,u)/(1-e(x,u))}{e(x)/(1-e(x))}
   \le\Lambda,\qquad \Lambda\ge1.
\]
The condition presupposes overlap. At $\Lambda=1$ the latent variable does not alter assignment probabilities given $X$. At $\Lambda=2$ it may halve or double the odds. This is a different sensitivity scale from the selection advantages $s_0,s_1$. Doubling the odds has no universal translation into pass-rate points. Bounds for a given sensitivity model should enforce all the restrictions it implies. For instance, allowing each unit's inverse probability weight to vary independently can discard constraints linking the weights to the observed covariate and outcome distributions. \citet{dornguo} use quantile balancing to obtain sharp sensitivity bounds in this setting.

\begin{proposition}[Odds restrictions for a binary missing response]\label{prop:odds}
Under the latent exchangeability and assignment-odds restrictions above, fix a covariate stratum with $0<e(x)<1$ and a binary outcome. Let $m=\Prob(Y=1\mid D=1,X=x)$ and $u=\Prob(Y(1)=1\mid D=0,X=x)$. The sharp interval for $u$ is given by \eqref{eq:odds}.
\end{proposition}
\begin{proof}
Denote by $w(y)$ the density ratio for $Y(1)=y$ among controls relative to treated units. Bayes' rule gives the ratio for the latent covariate $U$ across these two groups as the inverse of the odds ratio in the display above. By conditional exchangeability, the induced ratio for $Y(1)$ is the conditional expectation of that latent ratio given $Y(1)=y,D=1,x$. Hence $\Lambda^{-1}\le w(y)\le\Lambda$ and $\E[w(Y)\mid D=1,x]=1$. If $u=\Prob(Y(1)=1\mid D=0,x)$, the two cells satisfy $u=mw(1)$ and $1-u=(1-m)w(0)$. Applying the ratio limits to both cells gives
\begin{equation}
 \max\{m/\Lambda,1-\Lambda(1-m)\}\le u\le
 \min\{\Lambda m,1-(1-m)/\Lambda\}.\label{eq:odds}
\end{equation}
At a feasible $u$ with $0<m<1$, set $w(1)=u/m$, $w(0)=(1-u)/(1-m)$. Construct $U=Y(1)$ with these two arm laws and draw $Y(0)$ independently with the observed control success rate in this stratum. The resulting latent propensity satisfies the stipulated odds restriction, and reproduces both observed outcome margins. The constant-outcome cases $m=0,1$ follow directly by absolute continuity. Thus weighting $u$ by $1-e(x)$ and adding $e(x)m$ gives sharp limits on the conditional \emph{treated potential mean}. \end{proof}
This stratum-level result bounds one arm's missing mean. Sharp ATE bounds require choosing the missing means of both arms jointly.

In Example~\ref{ex:tutor}, $m=0.7$, $e=0.4$, and $\Lambda=2$ give $u\in[0.4,0.85]$ and $\E[Y(1)]\in[0.52,0.79]$. Ignoring normalization would wrongly permit $u=1$. For a general outcome, moving extra weight from a lower to a higher observation increases the missing mean. Under the two extreme weights and $\Lambda>1$, normalization leaves upper-tail mass $1/(1+\Lambda)$, with fractional weighting at atoms. This explains the conditional quantiles in \citet{dornguo}. \citet{dvds} distinguish estimation of sharp endpoints from conservative inference under imperfect nuisance models.

Conditional $c$-dependence instead assumes $|\Pr(D=1\mid Y(d),X)-e(X)|\le c$ for each $d$ almost surely \citep{masten}. Here the unit is an assignment-probability difference. An odds multiplier has different probability-scale implications for common and rare treatments. \citet{frontier} invert the analysis to find where a particular conclusion fails.

\begin{example}[A software rollout and departures from parallel trends]\label{ex:rollout}
Consider two stable groups of servers observed before and after a software rollout. Only group 1 adopts after the first period. Assume no spillovers, no anticipation, well-defined versions, and full observation. Write $C_g$ for the observed mean change in group $g$ and $b_g$ for its mean change had neither group adopted. The effect on adopting servers is $\tau_{\rm adopt}=C_1-b_1$. Since $C_0=b_0$,
\[
 \tau_{\rm adopt}=(C_1-C_0)-(b_1-b_0).
\]
Parallel trends sets the second difference to zero. A claim $|b_1-b_0|\le\delta$ instead yields $[C_1-C_0-\delta,C_1-C_0+\delta]$. With unrestricted real-valued missing responses and this sole restriction on their mean, either endpoint is attainable by assigning the missing post-period mean accordingly. Known outcome limits can tighten it. A six-millisecond observed improvement relative to controls, coded as a positive gain, clears a two-millisecond deployment threshold for every compatible mean trend if $\delta\le4$ milliseconds. Earlier server logs show how far the groups' trends diverged before rollout. Using that divergence to choose $\delta$ requires judging whether the same limit would still hold afterward. \citet{rambachan} give sensitivity and inference methods for multiple periods, and \citet{frake} discuss applications.
\end{example}

\section{Incomplete observation, selective labels, and principal strata}\label{sec:selection}
A registrar who loses an exam record can still ask what score the student earned. What hourly wage did a job seeker earn at a firm that never hired them? There is no such wage. These two blanks call for different analyses. We can bound a missing score using the exam scale. For wages, we must first say which workers have a wage under both alternatives.

\subsection{Bounds from incomplete outcome records}
Consider a new study in which the intervention $D$ is randomly assigned and delivered. Everyone takes the exam, but the registrar can retrieve only some of the results. Let $R(d)$ indicate that an outcome would be recorded under arm $d$, let $r_d=\Prob(R=1\mid D=d)$, and let $\bar y_d=\E[Y\mid D=d,R=1]$ when $r_d>0$. \begin{proposition}[Bounds with missing outcomes]
Suppose both assignment arms have positive probability, $D\perp(Y(0),Y(1),R(0),R(1))$, and $R=R(D)$. The outcome $Y(d)$ exists for everyone, lies in $[a,b]$, and is observed as $Y=Y(D)$ when $R=1$. Allow arbitrary dependence of response $R(d)$ on the outcome. The sharp arm-specific interval is
\begin{equation}
 [\ell_d,h_d]=
 [r_d\bar y_d+(1-r_d)a,\;r_d\bar y_d+(1-r_d)b]. \label{eq:attr}
\end{equation}
\end{proposition}
\begin{proof}
Split the arm mean by $R(d)$. The recorded part contributes $r_d\bar y_d$, which is zero if the arm has no records. Randomization identifies both $r_d$ and this contribution. The unrecorded part is $1-r_d$ times a mean in $[a,b]$, and nonrespondents' outcomes are otherwise unrestricted. Completing the missing outcomes at opposite endpoints in the two arms gives the ATE interval $[\ell_1-h_0,h_1-\ell_0]$. Each endpoint is attained by a population that couples the two arms' marginal potential-outcome and response laws independently of assignment \citep{horowitz2000}.
\end{proof}

\begin{example}[An exam with incomplete follow-up]\label{ex:records}
Suppose the registrar recovers 80 results from 100 students assigned to tutoring, including 60 passes. Among 100 controls, the registrar recovers 90 results, including 45 passes. The respondent pass rates are $60/80$ and $45/90$, a gap of 25 points. Counting every assignee in the denominator gives arm intervals $[0.60,0.80]$ and $[0.45,0.55]$, hence an ATE interval $[0.05,0.35]$. At these population proportions, every compatible population gains at least five passes per 100. Some gain fewer than ten and others gain more. The width is $(2-r_1-r_0)(b-a)$. It shrinks to zero with full follow-up and can exceed the width-one result from voluntary treatment when both arms suffer severe attrition. Equal response rates alone would not make the respondent comparison causal.
\end{example}

A partially observed outcome can have narrower limits than $[a,b]$. Suppose each record in a randomized arm $d$ reveals an interval $[Y_{\rm lo},Y_{\rm hi}]$ containing $Y(d)$, with $Y_{\rm lo}=Y_{\rm hi}$ for an exact observation. Averaging $Y_{\rm lo}\le Y(d)\le Y_{\rm hi}$ gives the arm bounds $[\E(Y_{\rm lo}\mid D=d),\E(Y_{\rm hi}\mid D=d)]$. If every value in each recorded interval is possible and choices are unrestricted across records and arms, assigning the corresponding endpoint on each record attains each mean bound. If a censoring rule excludes a boundary but permits values arbitrarily close to it, the corresponding bound on a bounded mean can still be sharp.

\begin{example}[Database queries stopped at a time limit]\label{ex:timeouts}
Two query plans can trade places across workloads \citep{bao}. Randomize configurations A and B over the same workload and reset the machine state between runs. At a 100-second timeout, a censored runtime capped at 300 seconds is in $[100,300]$, including the boundary for a run stopped exactly at 100. Suppose 90\% complete under A at a mean of 40 seconds and 80\% under B at a mean of 32. A's mean ranges from $0.9(40)+0.1(100)=46$ to $66$ seconds, and B's from $45.6$ to $85.6$. Among completions B is eight seconds faster. Over all queries B minus A ranges from $-20.4$ to $39.6$ seconds. Increasing the timeout could reveal which plan actually finishes sooner.

\end{example}

\subsection{Conditional error rates with selective labels}\label{sec:selective}
A lender observes repayment only after issuing a loan. An audit of a risk score may nevertheless ask how often it flags cases that would have a favorable outcome if everyone received the same offer. The missing labels now affect both the numerator and the denominator.

\begin{proposition}[A conditional error rate under a common intervention]\label{prop:selective}
Fix a group of positive probability and suppress its index. Let $F$ be a binary flag observed before action $D$, and let $Y(1)=0$ denote a favorable outcome under action 1. Assume consistency, complete observation of $F$ and $D$, and complete follow-up under action 1. Within the group, let $\phi_1$ and $\phi_0$ be the probabilities of a recorded favorable outcome under action 1 with $F=1$ and $F=0$, respectively. Let $\nu_1$ and $\nu_0$ be the probabilities of receiving action 0 with $F=1$ and $F=0$. If $\phi_1+\phi_0>0$ and the missing labels are unrestricted, the sharp limits are
\[
 \frac{\phi_1}{\phi_1+\phi_0+\nu_0}\ \le\ \Pr(F=1\mid Y(1)=0,\text{ group})\ \le\
 \frac{\phi_1+\nu_1}{\phi_1+\phi_0+\nu_1}.
\]
\end{proposition}
\begin{proof}
Among cases assigned action 0, let $x$ be the mass of flagged cases that would have a favorable outcome under action 1, and $y$ the corresponding unflagged mass. Then $0\le x\le\nu_1$ and $0\le y\le\nu_0$. The rate $(\phi_1+x)/(\phi_1+\phi_0+x+y)$ increases weakly with $x$ and decreases weakly with $y$. Both $(x,y)=(0,\nu_0)$ and $(x,y)=(\nu_1,0)$ are compatible completions, and they give the lower and upper limits.
\end{proof}

\begin{example}[A pretrial risk score and false positives under release]\label{ex:fair}
Suppose a predecision score flags a person as high risk. Whether that flag is a false positive depends on what would happen under release on specified terms for a fixed period. Read $(\phi_1,\phi_0,\nu_1,\nu_0)$ from Proposition~\ref{prop:selective} as counts per 100 group members, equal to $(12,48,20,10)$ in group A and $(9,51,5,15)$ in group B. The other cases were released and rearrested. Among released people with no rearrest, the signed difference in flag rates is $12/60-9/60=0.05$. In the full pretrial population under release, the two groups' completions can be chosen independently, so the sharp interval for the signed disparity (A minus B) is $[L_A-U_B,\,U_A-L_B]$. Here it runs from $12/70-14/65=-0.044$ to $32/80-9/75=0.280$ (rounded). The ordering of the groups can reverse.

This disparity holds the release intervention fixed. Asking whether showing the score changes judges' decisions is a different causal question. \citet{psa} randomized access to the assessment to study that question. \citet{coston} study fairness across plausible predictors under selective labels. For a counterfactual-fairness criterion that intervenes on a protected attribute, the assumed causal structure can also affect the answer \citep{kilbertus}.
\end{example}

\subsection{Outcomes defined only after selection}
A missing exam score or release outcome could in principle have been observed under the specified intervention. An hourly wage requires employment in that intervention. To compare two such wages we must first define the population in which both exist.
\begin{definition}[Principal stratum and always-selected effect]\label{def:principal}
Let $S(d)$ indicate whether a unit would be selected under treatment $d$. A \emph{principal stratum} is the set of units with a specified joint pair $(S(0),S(1))$ \citep{frangakis}. If $W(d)$ is defined only when $S(d)=1$, the always-selected stratum is $A=\{S(0)=S(1)=1\}$. Its effect is $\tau_A=\E[W(1)-W(0)\mid A]$ when $\Prob(A)>0$ and both potential outcomes have finite means in that stratum.
\end{definition}
For job training, let $S(d)$ indicate employment and $W(d)$ be the wage when employed. If $e_d=\Pr(S(d)=1)$, $S(1)\ge S(0)$ almost surely, and $e_0>0$, all employed controls are always-employed. Among employed trainees their share is $\rho=e_0/e_1$. An observed rise in employment alone would allow some workers to leave employment while others enter.

\begin{proposition}[Lee trimming bounds]
Assume both arms are randomized with positive probability independently of all potential employment and defined wages, observed employment and wages obey consistency, $S(1)\ge S(0)$ almost surely, and $e_0>0$. Wages are observed whenever employed and are integrable there. Write $\rho=e_0/e_1$, $F_1$ for the wage distribution function among employed trainees, $Q_1(u)=\inf\{w:F_1(w)\ge u\}$ for its quantile ($0<u<1$), and $m_{0S}$ for the mean among employed controls. The lowest possible mean wage for the unknown always-employed share comes from retaining the bottom $\rho$ fraction of treated wages. The highest comes from retaining the top $\rho$. Thus, for integrable wages,
\begin{equation}
 \tau_A\in\left[
 \rho^{-1}\int_0^\rho Q_1(u)\,du-m_{0S},\
 \rho^{-1}\int_{1-\rho}^{1} Q_1(u)\,du-m_{0S}
 \right].\label{eq:lee}
\end{equation}
\end{proposition}
\begin{proof}
Write $h(w)\in[0,1]$ for the probability that a treated worker earning $w$ belongs to the always-employed stratum. Its average under $F_1$ must be $\rho$. For $0<\rho<1$ let $q=Q_1(\rho)$. Set $h_*(w)=1$ below $q$ and zero above it, using a fraction at $q$ if needed to retain mass $\rho$. Since $(w-q)(h(w)-h_*(w))\ge0$ and both rules retain the same mass, integration yields $\int w h\,dF_1\ge\int w h_*\,dF_1$. Selecting the upper tail gives the reverse extremum. Either labeling can be coupled with the wage law of employed controls, so both endpoints are attainable. If $\rho=1$ all wages are retained and the endpoints coincide \citep{lee}. \end{proof}
If selection is weakly decreasing, the roles of the arms reverse. With a zero always-employed share the conditional target is undefined.

\begin{example}[Which workers determine a wage comparison?]\label{ex:wage}
Suppose employment rises from $0.60$ to $0.80$, so three quarters of the treated workers belong to the target stratum. Treated hourly wages are \$16, \$20, \$24, and \$36 with shares $3/8,1/8,2/8,2/8$. The employed controls earn \$21 on average. To obtain the lowest treated mean, discard the two eighths at \$36. To obtain the highest, discard two of the three eighths at \$16. The retained means are \$19.33 and \$26.00, giving $[-\$1.67,\$5.00]$ per hour for the always-employed. Total earnings over a fixed period, with zero earnings for the unemployed, would define a different full-population outcome and include the employment effect.
\end{example}

In the randomized U.S.\ Job Corps evaluation, wages were observed only for participants who worked. If a training offer brings additional workers into employment, a comparison of employed workers across the two arms reflects changes both in what workers earn and in who earns a wage. \citet{lee} bounded the mean wage effect among those who would work under both assignments. Under the assumption that the offer would prevent no one from working, every employed control belongs to this group. Among employed workers offered training, membership in this group is unknown. Keeping the lowest or highest wages consistent with its size gives the two bounds. Example~\ref{ex:wage} illustrates the calculation with constructed wages.

\begin{example}[Cognitive function among intensive-care survivors]\label{ex:icu}
\citet{colantuoni} draw on an intensive-care trial in which 12-month mortality was 41\% under the intervention and 62\% under control. The survivors in the two arms need not represent the same patients. Under the additional assumption that the intervention would cause no individual to die who would otherwise survive, the reported survival rates put the always-survivor share among intervention survivors at about $0.38/0.59=0.64$. With complete cognitive follow-up among survivors, trimming the score distribution of intervention survivors in either direction would bound the effect for that stratum. The two group means alone do not supply its quantiles.

To see how the sign can change, consider separate, constructed rates per 100 assignees with complete follow-up. Under control, 60 survive and 36 regain independent function. Under treatment, 80 survive and 52 regain function. With the same survival monotonicity, 20 of the 80 survive only under treatment. Between $52-20=32$ and 52 of the 60 always-survivors could regain function under treatment. The sharp difference for this stratum is $[(32-36)/60,(52-36)/60]=[-0.067,0.267]$ to three decimals. The observed survivor comparison, $52/80-36/60=0.05$, conceals both possibilities. Assigning recovered patients first to one stratum and then to the other attains the two limits.
\end{example}
Related analyses concern outcomes defined only after survival \citep{zhangrubin} or infection in vaccine trials \citep{gilbert}. For a binary outcome, suppose that a fraction $\rho>0$ of an observed group belongs to the target stratum. If $q$ is the success rate in that stratum and $v$ the rate among the remaining units, the observed rate satisfies $m=\rho q+(1-\rho)v$ \citep{horowitz1995}. Requiring $q,v\in[0,1]$ gives
\[
 \max\{0,(m+\rho-1)/\rho\}\le q\le\min\{1,m/\rho\}.
\]
For $\rho<1$, every $q$ in the interval yields an admissible $v=(m-\rho q)/(1-\rho)$. When $\rho=1$, the observed rate equals the target rate. Example~\ref{ex:icu} attains the two endpoints by allocating recoveries across strata.

Selection may increase in some baseline strata and decrease in others. Under monotonicity within each stratum, trim the arm with the higher selection rate there. Weight the resulting contrasts by the distribution of baseline covariates among those who would be selected under both assignments \citep{semenova}. An employer observed after training plays a different role. If training moves workers from firm A to firm B, the treated employees at B include movers. An effect among workers who would be at B under both assignments concerns the joint pair of potential employers. Conditioning on the observed employer reveals only one member of that pair \citep{frangakis}.

\section{Instruments, noncompliance, and population effects}\label{sec:iv}

Suppose the college randomizes invitations to tutoring. It records each student's invitation $Z$, actual attendance $D$, and binary exam result $Y$. Some students may decline an invitation, and others may attend without one. Assume no interference. The \emph{exclusion restriction} says that the invitation changes results only through attendance. If the invitation itself contains exam tips, it could help even a student who stays away. Let $D(z)$ be potential attendance under invitation status $z$, and $Y(z,d)$ the response if invitation and attendance were set to $z,d$. Exclusion is $Y(z,d)=Y(d)$ for every $z,d$ almost surely. The two invitation arms have positive probability, $D=D(Z)$, $Y=Y(D)$, and $Z\perp(D(0),D(1),Y(0),Y(1))$. Define a response type $t=(D(0),D(1),Y(0),Y(1))$ and let $\pi_t$ denote its population probability. There are sixteen types. For each $z,d,y$, impose
\begin{equation}
 \sum_t\ind\{D_t(z)=d,\;Y_t(d)=y\}\pi_t=\Prob(D=d,Y=y\mid Z=z).
 \label{eq:iv}
\end{equation}
Randomization makes the type distribution common to both invitation arms, and exclusion fixes the type's exam result once attendance is specified. Conversely, draw a type with any nonnegative normalized weights solving \eqref{eq:iv} and randomize $Z$ independently. This constructs a population reproducing every cell. Minimizing and maximizing $\sum_t\pi_t\{Y_t(1)-Y_t(0)\}$ therefore gives the sharp binary instrumental-variable (IV) bounds of \citet{balkepearl}. \citet{swanson} compare the bounds under weaker or stronger IV premises.

\paragraph{How the IV bounds relate to the Manski bounds.}
For the same population receipt ATE, every compatible IV law also satisfies consistency and outcome support. Forgetting $Z$ leaves a completion of the observed $(D,Y)$ table. Hence $\mathcal I_{\rm IV}(P_{ZDY})\subseteq\mathcal I_{\rm Manski}(P_{DY})$. Intersecting these two sharp intervals cannot tighten the IV interval. The support-only interval is still informative if exclusion is doubtful. A substantive restriction outside the IV model, such as monotone treatment response, belongs inside the optimization (Example~\ref{ex:invite}). A \emph{monotone instrumental variable} in the sense of \citet{manskipepper} imposes an order on $\E[Y(d)\mid Z=z]$ across $z$; this mean order alone does not justify the common type distribution in \eqref{eq:iv}.

\subsection{The effect of assignment, the complier effect, and the ATE}
Under monotone uptake, $D(1)\ge D(0)$ almost surely. A complier is a unit with $D(0)=0,D(1)=1$. To see what random assignment identifies, write the outcome difference under randomization and exclusion as
\[
 \E[Y(D(1))-Y(D(0))]=\E[(Y(1)-Y(0))(D(1)-D(0))].
\]
Under monotone uptake the last factor is the complier indicator. The \emph{first stage}, the difference in attendance between invitation arms, is then the complier share. Dividing identifies their mean effect whenever this share is positive. The population bounds remain defined at a zero first stage. \citet{imbensangrist} develop this local average treatment effect.

\begin{corollary}[Population effect under monotone uptake]
For a valid randomized binary instrument, binary outcomes, and monotone uptake, put $\Delta_Z=\E[Y\mid Z=1]-\E[Y\mid Z=0]$, $p_A=\Prob(D=1\mid Z=0)$, and $p_N=\Prob(D=0\mid Z=1)$. Let $s_A=\Prob(Y=1,D=1\mid Z=0)$ and $s_N=\Prob(Y=1,D=0\mid Z=1)$. If the observed law is compatible with these restrictions, the sharp population ATE interval is
\[
 [\Delta_Z+s_A-s_N-p_A,\ \Delta_Z+s_A-s_N+p_N].
\]
\end{corollary}
\begin{proof}
The complier contribution is $\Delta_Z$, by the identity above. Among always-takers we observe the treated success mass $s_A$ and lack the untreated success mass in $[0,p_A]$. Among never-takers we observe the untreated success mass $s_N$ and lack the treated mass in $[0,p_N]$. The two missing masses concern disjoint groups. Assigning them their opposite extremes preserves every observed cell and attains both endpoints. Their sum of widths is $p_A+p_N$, the share whose treatment the instrument never changes.
\end{proof}

The IV model entails $\sum_y\max_z\Pr(D=d,Y=y\mid Z=z)\le1$ for each $d$: each cell is drawn from units with $Y(d)=y$, disjoint across $y$. Violation by population probabilities falsifies the model. Satisfaction alone cannot establish exclusion. A small first stage also makes the complier ratio sensitive to sampling error.

\begin{table}[htbp]
\centering
\caption{An illustrative encouragement design. Entries are percentages within invitation arm.}\label{tab:iv}
\begin{tabular}{lrrrr}\toprule
&\multicolumn{2}{c}{Stayed away}&\multicolumn{2}{c}{Attended}\\
\cmidrule(lr){2-3}\cmidrule(lr){4-5}
Assignment & Failed & Passed & Failed & Passed\\\midrule
No invitation &48&32&6&14\\
Invitation &18&12&26&44\\\bottomrule
\end{tabular}
\end{table}

\begin{example}[Invitations to tutoring]\label{ex:invite}
Suppose invitations are equally likely. Pooling the two rows of Table~\ref{tab:iv} gives $\Pr(D=0,Y=0)=0.33$ and $\Pr(D=1,Y=1)=0.29$. Thus $q=0.62$ and the support-only Manski interval is $[-0.38,0.62]$. Using the valid instrument gives $[-0.08,0.42]$ (Appendix~\ref{sec:appendix}). Because the instrument interval lies inside the support-only interval, intersecting the two changes nothing.

To see what an additional restriction can do, impose monotone uptake. Always-attenders, compliers, and never-attenders have masses $0.20,0.50,0.30$. For compliers the two pass rates are $(0.44-0.14)/0.50=0.60$ and $(0.32-0.12)/0.50=0.40$. Their effect is $0.20$, contributing $0.10$ to the population ATE. The always-attenders' treated success mass is $0.14$; the never-attenders' untreated success mass is $0.12$. Without further restrictions those groups can contribute $[-0.06,0.14]$ and $[-0.12,0.18]$, giving the same population interval $[-0.08,0.42]$. The complier effect and the population ATE are different targets: intersecting the latter's interval with the complier point would be unjustified.

Now assume also that nobody loses a pass because of tutoring. This is MTR for the outcome, distinct from monotone uptake of tutoring. Alone it gives $[0,0.62]$; intersecting this with the IV interval gives $[0,0.42]$. In one population satisfying both restrictions, the complier contribution is still $0.10$ and the other two contributions are nonnegative. For the lower endpoint give every always- and never-attender the same outcome under either treatment. For the upper, give always-attenders zero without tutoring and never-attenders one with it. In each case the complier margins admit a coupling with 40\% always passing, 20\% benefiting, and 40\% always failing. These completions attain the sharp joint interval $[0.10,0.42]$. The lower ten-point gain is lost if one merely intersects the reported ATE intervals.
\end{example}

\begin{example}[Survival in a randomized vitamin A offer]\label{ex:vitamin}
In the vitamin A field trial villages were randomized to offer supplementation or serve as controls \citep{sommerzeger}. In the 23,682-child table of \citet[Table~1]{balkepearl}, all controls were untreated and $11{,}514/11{,}588$ survived. In offer villages, $2{,}385/2{,}419$ nonrecipients and $9{,}663/9{,}675$ recipients survived. One-sided access identifies mean survival without receipt from controls. Under the IV conditions, survival with receipt remains unobserved for never-recipients. Hence
\[
 \widehat{\mu}_0=11{,}514/11{,}588,\qquad
 \widehat{\mu}_1\in[9{,}663/12{,}094,\ (9{,}663+2{,}419)/12{,}094].
\]
Subtracting gives estimated sharp bounds of $[-0.1946,0.0054]$ for the population survival difference under receipt versus no receipt. The companion verifies joint attainability from the published cells. The interval reflects the missing survival outcomes under supplementation. A confidence interval must also account for the fact that villages were the units of randomization.
\end{example}

\begin{example}[What a housing voucher lottery can establish]\label{ex:mto}
Moving to Opportunity randomized housing voucher offers. For children younger than 13 at assignment, experimental-voucher take-up was about 48\% \citep[Table~2]{chetty}. Compare the experimental offer with control. Receipt of this specific voucher was one-sided. For a binary outcome such as college attendance, the corollary gives an estimated width $1-0.48=0.52$ for the population receipt effect, assuming exclusion, well-defined receipt and full outcome ascertainment. Its location requires the outcome cells. The lottery identifies the offer effect; children in non-taking families supply no outcomes under voucher use. Coding any move as receipt would change the analysis because control families could move independently.

\end{example}

\section{Joint potential outcomes, attribution, and mediation}\label{sec:worlds}

If a trial reports the same pass rate under both treatments, did either treatment help anyone? Everyone might have earned the same result either way. Or gains for some students might exactly offset losses for others. To distinguish these possibilities we need to know how the two outcomes are paired within students.

\subsection{Harm, benefit, and the joint response distribution}
\begin{definition}[Benefit, harm, and coupling]\label{def:couple}
For binary outcomes coded $1$ for success, let $B=\Prob(Y(0)=0,Y(1)=1)$ be the fraction of units that would succeed only under treatment and $H=\Prob(Y(0)=1,Y(1)=0)$ the fraction that would succeed only under control. We use \emph{benefit} and \emph{harm} in this outcome-specific sense. A \emph{coupling} is a joint distribution of $(Y(0),Y(1))$ with the specified marginal distributions. Marginal success rates determine $B-H=\tau$, while different couplings can give different values of $B$ and $H$.
\end{definition}
Consider a trial with full follow-up, binary outcomes and pretreatment features $X$. Assume consistency, conditional randomization $(Y(0),Y(1))\perp D\mid X$, and positivity for both arms at almost every target $x$. Then $r_d(x)=\Prob(Y(d)=1\mid X=x)=\Prob(Y=1\mid D=d,X=x)$. The unknown entry $h=\Prob(Y(0)=1,Y(1)=0\mid X=x)$ determines the entire two-by-two table. The other entries in this coupling, for $(1,1),(0,1),(0,0)$ respectively, are $r_0-h,\ r_1-r_0+h,\ 1-r_1-h$.
\begin{lemma}[Sharp bounds on the fraction of units with a worse outcome]\label{lem:harm}
Write $(v)_+=\max(v,0)$ and $H=\Prob(Y(1)<Y(0))$. Within a stratum $x$, a value $h$ is feasible exactly when all four cells are nonnegative, that is, when $\max\{0,r_0-r_1\}\le h\le\min\{r_0,1-r_1\}$. Unconstrained coupling within each stratum then gives the sharp population interval
\begin{equation}
 \E[(r_0(X)-r_1(X))_+]\ \le\ H\ \le\
 \E[\min\{r_0(X),1-r_1(X)\}].\label{eq:harm}
\end{equation}
\end{lemma}
\begin{proof}
This binary coupling argument gives the harm bounds studied by \citet{kallusharm}. The four cells sum to one for every admissible $h$, giving a valid conditional table at either endpoint. Mixing endpoint tables within strata preserves their two margins. Averaging these conditional laws over the observed distribution of $X$ constructs the required joint population.
\end{proof}
Since $B-H=\tau$, in a randomized tutoring trial with pass rates $0.70$ versus $0.40$, $H\in[0,0.30]$ and $B\in[0.30,0.60]$. Both extreme pairings have the same average gain of $0.30$. Taking the positive part after averaging can erase evidence of harm, since gains in other groups can cancel the losses.

\begin{example}[Aggregate gains and harm from job-search counseling]\label{ex:jobs}
Consider two equally prevalent strata with reemployment probabilities $(r_0,r_1)=(0.8,0.2)$ and $(0.2,0.8)$ in a constructed trial. Both aggregate arm rates are $0.5$. The first stratum must contain at least 60\% harmed, so at least 30\% of the whole population is harmed. The upper bound is $0.5$ with or without the covariates. Knowing the baseline stratum rules out zero harm even though the overall mean effect is exactly zero.

In the French experiment of \citet{behaghel}, changing the offer from private to public job-search counseling yielded an estimated 1.22 percentage-point gain in six-month reemployment, with a 90\% confidence interval of $[-0.35,2.8]$ points \citep{risk}. The unadjusted lower harm bound was zero. After accounting for baseline covariates, the estimated lower harm bound and its lower confidence limit were positive \citep[Fig.~4]{kallusharm}. The two-stratum table explains the mechanism; its entries are illustrative.
\end{example}

For a finite outcome, write $\gamma_{ij}(x)$ for the conditional probability that $Y(0)=i$ and $Y(1)=j$. Its row sums are $p_{0i}(x)$ and its column sums are $p_{1j}(x)$, the arm probabilities identified at a given $x$. Suppress $x$ for readability. For a cost $c_{ij}$, the sharp lower bound on its expectation is
\[
 \min_{\gamma\ge 0}\sum_{ij}c_{ij}\gamma_{ij}
 \quad\text{subject to}\quad
 \sum_j\gamma_{ij}=p_{0i},\qquad \sum_i\gamma_{ij}=p_{1j}.
\]
For example, $c_{ij}=\ind\{j<i\}$ counts units harmed by treatment. Every feasible table gives a possible population under the unrestricted coupling model. To bound the minimum from below, choose numbers $f_i,g_j$ satisfying $f_i+g_j\le c_{ij}$ for all $i,j$. Multiplication by $\gamma_{ij}$ and summation give
\[
 \sum_i f_i p_{0i}+\sum_j g_j p_{1j}
 \le \sum_{ij} c_{ij}\gamma_{ij}.
\]
Thus even a suboptimal feasible choice supplies a lower bound. Maximizing the left-hand side yields equality with the minimum by finite-dimensional linear programming duality \citep{peyrecuturi}. For a continuous outcome approximated by bins, a numerical bound also depends on how the cost varies within each bin.

The same optimization bounds the distribution of unit-level effects. At a threshold $z$, take $c_{ij}=\ind\{j-i\le z\}$. Its expectation is the fraction whose gain is at most $z$. In a trial where half of each arm passes, the difference between the two arm-specific quantiles is zero at every quantile level. Pairing identical binary outcomes gives everyone zero gain. Pairing opposite outcomes gives half the population a gain of one and half a loss of one. The arm distributions therefore identify the difference of their quantiles while leaving quantiles of the unit-level effect undetermined. An extremizing coupling can also vary with $z$; pointwise sharp bounds do not imply that a single population traces a whole envelope. \citet{fanpark} develop distributional bounds and inference.

\subsection{Attribution given a factual outcome}\label{sec:attribution}
A population probability of benefit and a retrospective claim about an observed event condition on different information. Suppose $A$ is binary and $F(a)$ indicates an unfavorable decision under $a$. Among units that chose $A=1$, let $m=\Pr(F(1)=1\mid A=1)>0$ and $v=\Pr(F(0)=1\mid A=1)$. Consistency identifies $m$. Evidence on the other mean $v$ might come from a representative trial combined with the factual choice data, as shown in Section~\ref{sec:fusion}. Given both margins, what fraction of the observed unfavorable decisions would have changed under $A=0$?

\begin{proposition}[Probability of necessity]\label{prop:pn}
With unrestricted binary response pairings given $A=1$, the sharp bounds are
\[
 \frac{(m-v)_+}{m}\le \mathrm{PN}=\Pr(F(0)=0\mid A=1,F=1)
 \le\frac{\min(m,1-v)}{m}.
\]
\end{proposition}
\begin{proof}
Among units with $A=1$, the joint mass with $F(1)=1$ and $F(0)=0$ is the intersection of events with masses $m$ and $1-v$. The four joint cells are nonnegative precisely when their intersection lies between $(m-v)_+$ and $\min(m,1-v)$. Each such table preserves the two known margins. If $v$ is unrestricted, identical decisions under either action give $\mathrm{PN}=0$, while $v=0$ permits $\mathrm{PN}=1$. For known $v$, divide the joint-mass limits by $m$ \citep{tianpearl,mueller}.
\end{proof}

\begin{example}[Was the requested amount necessary for a loan denial?]\label{ex:necessity}
Lowering the requested amount in a saved application and rerunning a fixed classifier answers a question about a file edit. Had the applicant requested a smaller loan, the monthly payment might also have changed. Let $a=1$ denote the larger request, $a=0$ the smaller one, $M(a)$ the resulting loan terms, and $X$ the stable inputs. The fixed classifier returns the denial indicator $F(a)=f(a,M(a),X)$. A known mechanism for every downstream input could determine both predictions \citep{karimi}. Suppose instead that among large requests the actual denial rate is $0.8$ and admissible interventional evidence puts the denial rate at $0.2$ if those same applicants had requested less. At most $0.2$ can be denied under both requests; at least $0.6$ of all large requests must switch from denial to approval. Among the denied large requests the fraction switching lies in $[0.75,1]$. These limits are sharp if the classifier and admissible input responses allow the extremal pairings. Additional known restrictions on $f$ and $M(a)$ can narrow them. The fraction does not identify which particular denials would reverse.
\end{example}

\subsection{Nested counterfactuals and mediation}
Following the direct and indirect effect formulation of \citet{robinsgreen}, consider a binary mediator $M$ lying between randomized treatment $D$ and outcome $Y$. Write $M(d)$ for the mediator under treatment $d$ and $Y(d,m)$ for the response if both treatment and mediator were set to $d,m$. Assume these interventions are well defined for each unit. \emph{Composition} gives $Y(d)=Y(d,M(d))$, and consistency gives $M=M(D)$ and $Y=Y(D,M(D))$. The pure natural direct effect is $\E[Y(1,M(0))-Y(0,M(0))]$. One term requires the response under treatment with the mediator set to the value it would take without treatment. To derive a bound, form response types
\[
 t=(M(0),M(1),Y(0,0),Y(0,1),Y(1,0),Y(1,1)).
\]
For binary variables there are 64 types. Assume $D\perp t$, both treatment arms have positive probability, and $(M,Y)$ are observed in both arms. Allow arbitrary joint probabilities on the 64 types, including dependence between mediator and outcome responses. For each $(d,m,y)$, the observed cell probability conditional on assignment $d$ equals the sum of the type weights over $M(d)=m$ and $Y(d,m)=y$. Use one nonnegative weight vector across arms and impose normalization. Minimize and maximize $\sum_t\pi_t\{Y_t(1,M_t(0))-Y_t(0,M_t(0))\}$ over the type weights $\pi_t$. Necessity follows from randomization and consistency for the treatment and mediator interventions. For sufficiency, draw a type from any feasible vector and assign treatment independently; the resulting law reproduces each observed cell. \citet{sjolander} studies analytical bounds with a confounded mediator. The response-type construction makes the same source of ambiguity explicit and gives sharp limits without assuming that the mediator is as-if randomized within treatment. A second randomized intervention that sets mediator values can supply additional constraints. Its observed cell probabilities still identify marginals, and cross-world pairings must be checked separately \citep{richardson2014,sachs,zhang}.

\section{Combining studies and transporting effects}\label{sec:fusion}
Two studies can resolve different unknowns. A registry records what happens under ordinary choice; a randomized trial can identify means under assigned treatment. Before combining them, ask whether the trial identifies the response means in the population represented by the registry. The next two calculations show what follows with and without that link.

\subsection{Combining observational and experimental margins}
Let a registry give the target population's ordinary treatment share $0<p=\Pr(D=1)<1$ and binary success rates $m_d=\Pr(Y=1\mid D=d)$. A randomized trial measures the same outcome at the same horizon under the same interventions, with complete ascertainment and both assignments represented. To use its arm means $\mu_d$ here requires $\mu_d=\E_{\rm target}[Y(d)]$. Randomization identifies trial means; representative enrollment or a defensible transport assumption links them to the registry. The trial need not record natural treatment choice. Splitting each mean by natural choice yields the missing registry rates

\[
 u=\Prob(Y(1)=1\mid D=0)=\frac{\mu_1-pm_1}{1-p},\qquad
 v=\Prob(Y(0)=1\mid D=1)=\frac{\mu_0-(1-p)m_0}{p}.
\]
If either quantity is outside $[0,1]$ at the population level, the inputs cannot represent this common population. If both are in range, the two response margins in each natural-choice group are known. Write $B=\Prob(Y(1)>Y(0))$, $F_L(x,y)=(y-x)_+$ and $F_U(x,y)=\min(y,1-x)$ for the limits on benefit given control and treated success rates $(x,y)$. Applying the four-cell construction from Section~\ref{sec:worlds} yields
\[
 (1-p)F_L(m_0,u)+pF_L(v,m_1)\le B\le
 (1-p)F_U(m_0,u)+pF_U(v,m_1).
\]
Construct one table in each natural-choice group, mix them with weights $1-p,p$, and randomize trial assignment independently. This realizes both endpoints while preserving both observed laws.

\begin{example}[A trial and a registry with the same target population]\label{ex:registry}
Suppose $\mu_0=\mu_1=0.5$, $p=0.5$, and $m_0=m_1=0.8$. The trial alone allows $B\in[0,0.50]$. The registry alone gives exactly the same interval: only treated successes and untreated failures can benefit, their masses sum to $0.5(0.8)+0.5(0.2)=0.50$, and none need benefit. Enforcing both sources on one population fixes both previously missing success rates at $0.2$. Among natural nonusers the intervention therefore lowers the mean success rate by $0.6$, while among natural users it raises the mean by $0.6$. The combined sharp interval is $[0.30,0.50]$. The sources jointly establish that some units benefit and others are harmed despite a zero ATE.
\end{example}
Combining experimental and observational margins in this way also underlies work on probabilities of causation and counterfactual data fusion \citep{tianpearl,mueller,zhang}.

\subsection{Generalizing from a trial to a target population}
A college may have to choose a tutoring policy for all eligible students when only volunteers entered the trial. Let $S$ indicate trial membership in a target population with known share $0<s=\Prob(S=1)<1$. Here $\tau_S=\E[Y(1)-Y(0)\mid S=1]$ and $\tau_{\bar S}$ denotes the corresponding nonparticipant mean effect. Suppose randomization identifies $\tau_S$ among participants and there are no outcome data for nonparticipants. For outcomes in $[a,b]$, let $w=b-a$. Total expectation gives the sharp population bounds
\[
    s\tau_S-(1-s)w\ \le\ \tau\ \le\ s\tau_S+(1-s)w.
\]
To attain each endpoint assign the two opposite outcome limits to all nonparticipants. Under independent evidence that $|\tau_{\bar S}-\tau_S|\le\eta$, intersect the nonparticipant interval $[-w,w]$ with $[\tau_S-\eta,\tau_S+\eta]$ before averaging. The weight $s$ is the proportion of eligible people who participated. Counting trial rows in a merged data file gives this proportion only if the sampling design warrants it. \citet{chan} develops bounds for generalizing educational experiments. In an analysis of class size using Project STAR, \citet{lanners} use observational outcomes for the target and vary two restrictions jointly. One limits confounding in the target and the other limits differences between trial participants and the target. Their breakdown frontier shows which combinations preserve the conclusion about the sign.

\section{Computing bounds and proving their sharpness}\label{sec:compute}

A feasible population with a large gain establishes that the gain is possible. A relaxation of the causal model may allow gains no population could realize. Table~\ref{tab:methods} distinguishes these two kinds of evidence about an optimum.

\begin{table}[htbp]
\centering
\caption{Choosing a computation after specifying a population, estimand, and model.}\label{tab:methods}
\begin{tabular}{@{}>{\raggedright\arraybackslash}p{.21\linewidth}>{\raggedright\arraybackslash}p{.34\linewidth}>{\raggedright\arraybackslash}p{.37\linewidth}@{}}\toprule
Method & When it applies here & How to obtain or bound the extrema\\\midrule
Extreme completion & Bounded missing means with unrestricted completions & Construct compatible populations at both extremes.\\
Tail trimming & A known fraction of selected outcomes belongs to an unlabelled subgroup & Put subgroup members at the two tails of the observed distribution.\\
Linear programming & A finite latent law with linear constraints and a linear target & Match all observable cells and prove that feasible vectors represent admissible laws.\\
Symbolic linear bounds & A fixed response-type constraint matrix reused across studies & Enumerate dual expressions and evaluate their maximum or minimum at the observed law.\\
Polynomial optimization & Discrete models with nonlinear compatibility restrictions & For a minimum, bracket it between a global lower bound and the smallest feasible value found.\\\bottomrule
\end{tabular}
\end{table}

\subsection{How the dual problem gives a lower bound}
Write the finite equality-constrained problem as $\min\{c^\top w:Aw=b,\ w\ge0\}$. Here $b$ contains the observable probabilities, $w$ the unknown type masses, $A$ the known observation matrix and $c$ the query coefficients. The \emph{primal} problem searches over feasible populations. Its \emph{dual} searches for a weighted combination of the observed constraints that gives a lower bound on the effect in every feasible population. Every vector $\lambda$ satisfying $A^\top\lambda\le c$ gives a lower bound because every feasible $w$ satisfies
\[
     b^\top\lambda=w^\top A^\top\lambda\le w^\top c.
\]
Such a $\lambda$ is a \emph{dual certificate} for the inequality $c^\top w\ge b^\top\lambda$ for all feasible $w$. If one feasible $w$ attains equality, $b^\top\lambda$ is the minimum. For the maximum, $A^\top\lambda\ge c$ implies $c^\top w\le b^\top\lambda$ for every feasible $w$. Equality for one $w$ proves that the upper bound is sharp. In the tutoring example, order the observed cells $(D,Y)$ as $(0,0),(0,1),(1,0),(1,1)$, so that $b=(0.36,0.24,0.12,0.28)$. The coefficients $(0,-1,-1,0)$ assign to each record the smallest possible individual effect consistent with it. They are dual feasible for the lower problem. The coefficients $(1,0,0,1)$ assign the largest effect consistent with each record. Averaging these maxima bounds the cohort mean from above. The inner products with $b$ are $-0.36$ and $0.64$. The completions in Table~\ref{tab:witness} reach those values. For numerical work on probability masses with $\sum_j w_j=1$, let $\epsilon=\max_j[(A^\top\lambda)_j-c_j]_+$. Multiplying by $w$ shows that $b^\top\lambda-\epsilon$ is a lower bound on the minimum when the inputs and residual are evaluated exactly. This correction uses normalized type masses and does not extend unchanged to unbounded slack variables.

For a feasible finite LP with finite optimum, strong duality equates the largest dual lower bound with the smallest feasible primal objective. After redundant equality rows are removed, dual vertices supply candidate linear expressions in $b$ for fixed $A,c$. The sharp lower endpoint is their maximum and the upper endpoint is a minimum of the corresponding upper expressions. The active expression may change as $b$ changes, which matters for inference (Section~\ref{sec:inference}).

\subsection{Representing a causal graph as constraints}
For a binary node with $k$ binary parents there are $2^k$ parent configurations and $2^{2^k}$ deterministic response functions. A distribution over functions allows different units to obey different mechanisms. For the invitation example each of $D$ and $Y$ has one observed binary parent, so there are four functions for each and sixteen joint types. The invitation model permits arbitrary dependence between the two response functions, so we can assign a free probability to each joint type. In a graph that requires two latent mechanisms to be independent, arbitrary joint weights would discard that restriction. Imposing independence entails constraints such as $w_{ij}=w_{i+}w_{+j}$. Relaxing them may yield useful outer bounds, although the relaxation can admit populations the graph forbids.

LP solution time is polynomial in the size of the explicit input, which can itself grow doubly exponentially in the parent count. \citet{sachs} characterize graphs admitting symbolic linear bounds. \citet{zhang} give a finite canonical representation for discrete domains that accommodates several observed or experimental distributions. \citet{duarte} use polynomial optimization for more general discrete models. For a minimum, a global lower bound on a relaxation and the smallest feasible gain found bracket the causal optimum. If the former clears a deployment threshold, every admissible population clears it; one feasible gain below it disproves the guarantee. For continuous outcomes discretized by binning, also propagate the uncertainty within each bin.

\paragraph{Uncertainty about the graph.}
If one of several graphs governs the population, take the union of their compatible laws. The sharp lower bound is the infimum of graph-specific lower endpoints, and similarly for the supremum. The union may have gaps. \citet{bellot} exploit properties shared by graphs in a Markov equivalence class, whose members imply the same observable conditional independences. \citet{rossetto} construct an LP from an ordering of variables in a discrete counterfactual query. The order rules out some causal directions but leaves many direct effects and common causes possible.

\subsection{Optimization over learned causal models}
\citet{xia} fit graph-constrained neural models to observed and experimental distributions. Two models that meet every constraint exactly yet disagree on the query prove nonidentification. Agreement of fitted models can arise from a shared local optimum or an overly restrictive model family. Sharpness requires both an adequate family and global optimization, or a bound on the remaining optimization error.

\citet{padh} use stochastic response models and Monte Carlo integration for continuous, multivariate treatments. Excluding admissible response functions can narrow a fitted range; matching only selected moments can widen it by admitting incompatible laws. Neither approximation alone establishes coverage of all compatible effects. When the restrictions agree, Theorem~\ref{thm:dose} supplies an analytic test case.

\section{Sampling uncertainty for effects and identified sets}\label{sec:inference}
If the registrar's 100 records are a sample, a second sample can shift both endpoints even with the same population law. Identification describes what would remain unknown if that law were observed exactly. Inference asks what allowance to make for estimating it.

\begin{definition}[Confidence coverage for a set or a scalar]\label{def:coverage}
Let $O^n$ denote the sample, and let $\Pr_F$ denote probability over repeated samples under full law $F$ and the specified sampling design. A random interval $C(O^n)$ has $1-\alpha$ coverage for the \emph{identified set} if
$\Pr_F\{\mathcal I_\theta(T(F))\subseteq C(O^n)\}\ge 1-\alpha$ for each admissible $F$. For \emph{parameter} coverage the event is $\theta(F)\in C(O^n)$. Uniform asymptotic coverage over a model class requires the lower limit of the worst-case coverage over that class to be at least $1-\alpha$ as sample size grows.
\end{definition}
\citet{vansteelandt} use the terms \emph{ignorance region} for the population ambiguity and \emph{uncertainty region} when sampling variation is included. A region designed to cover the \emph{entire set} with probability at least $1-\alpha$ also covers the true parameter. An interval can cover a particular true value and still miss one end of the identified set. A procedure designed for the scalar target can therefore sometimes give a shorter interval. \citet{imbensmanski} construct intervals calibrated to cover the scalar parameter. \citet{stoye} clarifies the uniformity requirements when the identified interval is narrow.

\subsection{Finite-sample projection and coverage}
For binary treatment and outcome, both endpoints in \eqref{eq:q} depend on a single count. Define $K=\sum_{i=1}^n\ind\{D_i=Y_i\}$. Under independent, identically distributed sampling $K\sim\mathrm{Binomial}(n,q)$. Let $[q_L,q_U]$ be a binomial confidence interval for $q$. Projecting it to $[q_L-1,q_U]$ covers the whole population identified set whenever it covers $q$, since
\[
 [q-1,q]\subseteq[q_L-1,q_U]\quad\Longleftrightarrow\quad q_L\le q\le q_U.
\]
Both estimated endpoints vary with the same sample proportion. Increasing $n$ can estimate their locations more precisely even though their population separation is always one.

\begin{example}[Sampling error in the tutoring interval]\label{ex:confidence}
Now treat the 100 records in Example~\ref{ex:tutor} as an i.i.d.\ sample. For $K=64$ the equal-tailed 95\% Clopper--Pearson interval for $q$ is $[0.5379,0.7336]$ to four decimals \citep{clopper}. Thus
\begin{equation}
 \widehat{\mathcal I}=[-0.36,0.64],\qquad C_{.95}=[-0.4621,0.7336].\label{eq:confidence}
\end{equation}
The first interval uses the empirical law. The second procedure covers the whole population interval in at least 95\% of repeated samples. Clustering by classroom or fixing treatment totals by design changes the sampling calculation.
\end{example}

\subsection{Joint sampling uncertainty and nonsmooth endpoints}
Start with a simultaneous $1-\alpha$ confidence region $\mathcal C$ for the observational inputs. Optimize over full laws whose implied observed law lies in $\mathcal C$. Whenever the true observed law belongs to $\mathcal C$, every law compatible with it remains feasible. The projection therefore covers the entire identified set with probability at least $1-\alpha$. For two sources, separate 95\% intervals can jointly cover less than 95\%. Two 97.5\% marginal confidence regions have at least 95\% simultaneous coverage by the union bound, even with dependent samples. Impose both regions on the same full law before optimizing. For example, intersect simultaneous cell intervals with the simplex and any design restrictions. If the enlarged problem is still infeasible, every observed law in the confidence region conflicts with the assumed model. Account for clustering, randomization strata or survey weights when constructing $\mathcal C$.

Direct estimation can be more precise. A maximum of smooth functions is differentiable where a single branch is locally active. Ties can invalidate normal or naive bootstrap approximations \citep{intersection,levis}. A \emph{nuisance function}, such as an arm-specific conditional mean, enters the estimator. Cross-fitting estimates it outside each evaluation fold. Valid inference still requires the method's overlap, rate and regularity conditions, with folds defined at the independent unit for clustered data. If optimization stops early, use a lower bound on the infimum and an upper bound on the supremum over all laws admitted by $\mathcal C$. This enlarges the projected interval or leaves it unchanged, preserving its coverage probability. Using only the most extreme feasible values found could shrink the interval and reduce coverage.

\paragraph{Why prediction can help even when a plug-in bound is biased.}
Take the lower harm endpoint $L=\E[(r_0(X)-r_1(X))_+]$ in \eqref{eq:harm} and let $\Delta=r_0-r_1$. For every measurable $s(x)\in[0,1]$ the pointwise inequality $s(x)\Delta(x)\le\Delta(x)_+$ gives a population lower bound. Choose a binary selector, for example $s(x)=\ind\{\widehat\Delta(x)>0\}$ learned on independent training data. In a randomized trial with known probability $e(x)\in(0,1)$, the held-out score
\[
 s(X)\left\{\frac{(1-D)Y}{1-e(X)}-\frac{DY}{e(X)}\right\}
\]
has conditional expectation $s(X)\Delta(X)$ given $X$ and training. A held-out sample can therefore estimate this lower bound even if the classifier sometimes picks the wrong sign. Let $s_*(x)=\ind\{\Delta(x)>0\}$. For binary $s$, the loss in sharpness conditional on training is $\E[|\Delta(X)|\ind\{s(X)\ne s_*(X)\}\mid\mathrm{training}]$. Errors where the treatment contrast is near zero cost little. Ordinary one-sided inference for the evaluation mean needs its own sampling conditions, for example independent units, bounded inverse assignment weights and a nondegenerate variance for a normal approximation. Using the same labels to select and evaluate the signs invalidates this simple argument. \citet{kallusharm} develops inference for harm bounds using estimates of the conditional treatment contrast.

At a tie the directional derivative of $f(v_1,v_2)=\max(v_1,v_2)$ is $\max(h_1,h_2)$ in direction $(h_1,h_2)$. Thus Gaussian component estimates can yield the maximum of correlated Gaussian variables as the endpoint limit. \citet{fang} develop derivative-based inference for such maps.

\section{Policy contrasts and decisions under partial identification}\label{sec:decision}
Whether a change is worthwhile depends on what it replaces and what gain it must deliver. Let $G$ be a gain and $c$ the smallest gain worth its cost. A valid $L\ge c$ establishes that every compatible population gains enough, and $U<c$ rules out such a gain. If the sharp upper bound equals $c$, a gain of $c$ is possible precisely when some compatible law attains it.

\subsection{Comparators and policy gains}
Let $\pi(X)\in\{0,1\}$ denote a rule assigning a binary intervention using baseline information, and let $\pi_0$ be a fixed comparator. Under consistency, no interference, and a fixed target population and distribution of pretreatment $X$, define $V(\pi)=\E[Y(\pi(X))]$. The value gain is
\[
   V(\pi)-V(\pi_0)=\E[(\pi(X)-\pi_0(X))(Y(1)-Y(0))].
\]
If $\mathcal F(P)$ is the class of full populations in \eqref{eq:set}, evaluate the worst-case gain by minimizing this \emph{single contrast} over $F\in\mathcal F(P)$. Bounding the two policy values separately and subtracting their extremes can be unnecessarily pessimistic because the extrema may require different populations. If the rules agree for a unit, its contribution to the contrast is exactly zero. Optimizing the contrast preserves this information. With binary decisions and independently feasible conditional effect intervals $[L_x,U_x]$, a stratum where the proposed policy starts treatment contributes $L_x$ to the conditional worst case, whereas one where it stops treatment contributes $-U_x$. Coupled cross-stratum restrictions require a joint optimization.

\begin{figure}[tb]
\centering\includegraphics[width=\linewidth]{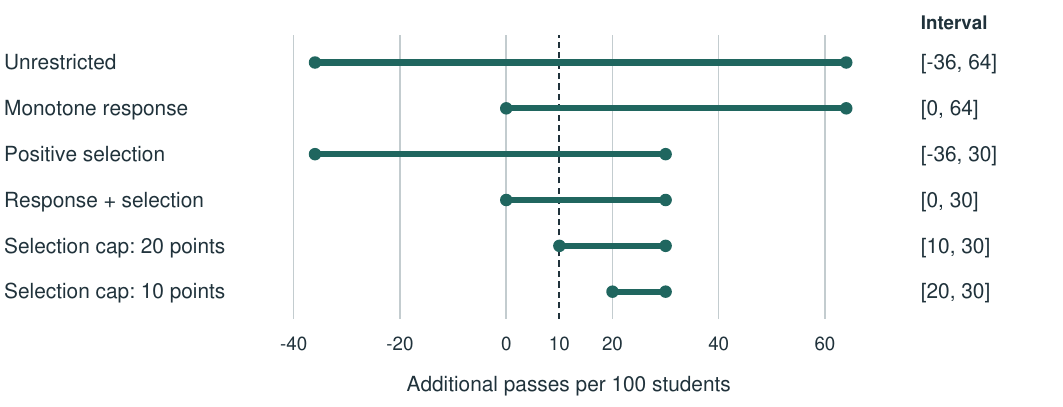}
\caption{Universal versus no tutoring, in additional passes per 100 eligible students. The dashed line marks the ten-pass policy threshold. The cap rows assume a positive selection advantage bounded under each treatment, as defined in Section~\ref{sec:assumptions}.}\label{fig:bounds}
\Description{The unrestricted interval is minus 36 to 64, monotone response is zero to 64, positive selection is minus 36 to 30, and both give zero to 30. A twenty-point selection cap gives 10 to 30 and a ten-point cap gives 20 to 30.}
\end{figure}

\begin{example}[Expanding voluntary tutoring or starting from no program]\label{ex:expansion}
A college considering universal tutoring might be starting a program or expanding one. With no existing program, the gain per eligible student is the population ATE, $\tau$. If tutoring is already available to volunteers, students who already attend receive the same treatment under either policy. Under the same staffing, treatment versions, and no interference, the gain becomes
\[
 G=\E[Y(1)-Y(D)]=(1-p)(u-m_0).
\]
In the running example the unrestricted ATE is $[-0.36,0.64]$. For expansion from voluntary attendance, $p=0.40$, $m_0=0.40$, and $0\le u\le1$ instead give $G\in[-0.24,0.36]$. The lower endpoint is attained if every current nonattendee would fail with tutoring. The upper endpoint is attained if every one of them would pass.

Suppose the college values each pass equally and requires ten additional passes per 100 eligible students under either comparison. With a positive selection advantage capped at twenty points, $u\in[0.50,0.70]$. Universal tutoring versus none then gives $\tau\in[0.10,0.30]$ (Figure~\ref{fig:bounds}), while expansion of the voluntary program gives $G\in[0.06,0.18]$. The known completion in Section~\ref{sec:manski} attains gains of 0.14 and 0.06, respectively. Only the first comparison guarantees ten extra passes at these population proportions. A cost per additional attendee would call for a comparator-specific threshold.
\end{example}

Sampling matters at the threshold in Example~\ref{ex:expansion}. For independent students, condition on the two group sizes. Under the twenty-point cap, $\tau\ge m_1-m_0-0.20$. Subtract a 97.5\% one-sided upper binomial limit for $m_0$ and $0.20$ from a 97.5\% one-sided lower limit for $m_1$. The union bound gives at least 95\% lower coverage for $\tau$. For $28/40$ and $24/60$ the result is $-0.200$. The observed lower endpoint of $0.10$ therefore gives little assurance that the larger population clears the college's threshold.

\subsection{Stochastic policies and incomplete action support}\label{sec:systems}
The randomized article displays in the Yahoo! news study illustrate how a log can identify rewards for actions it sometimes takes \citep{replay}. Filtering an article out before ranking removes that information \citep{defsupport}. For a fixed policy there is a simple expression for how much the missing rewards matter.

Let $X$ be pre-display context, $A$ the displayed item, and $R(a)\in[0,1]$ its potential reward. The action set is finite. A fixed stochastic policy draws $a$ with probability $\pi(a\mid X)$ independently of the potential rewards given $X$. Its value per impression is $V(\pi)=\E[\sum_a\pi(a\mid X)R(a)]$, under the same context distribution as the log. Assume consistency, a one-step decision with no interference, and randomized logging $A\perp(R(a))_a\mid X$ with known propensities $e_a(X)=\Prob(A=a\mid X)$. For each supported action $a\in S(x)=\{a:e_a(x)>0\}$, randomization identifies $m_a(x)=\E[R\mid X=x,A=a]$. For an unsupported action the reward mean can still range from zero to one. Define
\[
 V_{\rm seen}=\E\!\left[\sum_{a\in S(X)}\pi(a\mid X)m_a(X)\right],
 \qquad u_\pi=\E\!\left[\sum_{a\notin S(X)}\pi(a\mid X)\right].
\]
\begin{proposition}[Policy value under deficient support]
Splitting the policy value into its supported and unsupported terms gives
\begin{equation}
 V(\pi)\in[V_{\rm seen},\,V_{\rm seen}+u_\pi].\label{eq:off}
\end{equation}
\end{proposition}
\begin{proof}
Complete the unobserved rewards for every unsupported context--item pair with zeros or ones. The logging distribution is identical under both completions, which proves sharpness. \end{proof}
For two fixed policies define $c_a(x)=\pi(a\mid x)-\pi_0(a\mid x)$ and $C=\E[\sum_{a\in S(X)}c_a(X)m_a(X)]$. The sharp interval for $V(\pi)-V(\pi_0)$ is
\[
 \left[C+\E\!\sum_{a\notin S(X)}\min\{c_a(X),0\},\quad
       C+\E\!\sum_{a\notin S(X)}\max\{c_a(X),0\}\right].
\]
For the lower endpoint put an unsupported reward at one where its coefficient is negative and at zero where it is positive. Reversing the choices attains the upper endpoint. Thus an untried article adds uncertainty only to the extent that the policies differ on how often to show it. This is Lemma~\ref{lem:shared} applied to two rules acting on the same readers.

In Example~\ref{ex:news}, $V_{\rm seen}=0.12$ and $u_\pi=0.08$. Subtracting the incumbent's known rate of $0.15$ from $[0.12,0.20]$ gives $[-0.03,0.05]$. Exploring a previously excluded action can identify its mean reward, although a small display probability can leave a large standard error. If displays influence future contexts, \eqref{eq:off} describes only the one-step decision (Section~\ref{sec:regimes}).

\subsection{Policy improvement and minimax regret}
Selecting the rule with the largest estimated lower bound changes the inference problem. A confidence bound calibrated for a fixed rule need not cover the gain of the rule selected on the same data. Evaluate it on independent observations or use simultaneous coverage for all candidate rules. \citet{kallus} give methods for policy improvement under bounds on assignment weights.

The college may still have to choose even if neither policy is best for every compatible population. For a given causal law, \emph{regret} is the attainable welfare of its best allowed action minus that of the chosen action. Minimax regret chooses an action minimizing this loss in the worst compatible law. For a binary choice with net benefit $\tau-c$, the largest regret from universal tutoring is $\max(0,c-L)$. The largest regret from choosing no tutoring is $\max(0,U-c)$. With $[-0.36,0.64]$ and $c=0.10$ these are $0.46$ and $0.54$. Among these two deterministic choices, minimax regret selects universal tutoring. Requiring a guaranteed net gain over no tutoring would select no tutoring instead \citep{manski2007}.

\subsection{Value of additional evidence}
In Example~\ref{ex:records}, each recovered exam fixes one previously unknown binary outcome. Each arm has 100 assignees, so one recovered result narrows the empirical ATE interval by one percentage point. \citet{coppock} study how a second sample of nonrespondents can narrow bounds in randomized experiments. In Example~\ref{ex:news} an untried display matters for a policy contrast only where the policies assign it different probabilities. By contrast, enrolling another unit in a parallel-arm trial cannot recover the second outcome for a unit already enrolled (Proposition~\ref{prop:individual}).

An empirical report should name the target population, the intervention and its comparator, and the threshold at stake. Report the identified interval, uncertainty from estimating its endpoints, and any remaining optimization gap. These quantities tell the reader whether another sample, a tighter optimization, or observations of a previously missing response could change the decision.

\begin{acks}
The authors conceptualized the study and drafted the manuscript. Generative AI, specifically OpenAI's ChatGPT, was used to critique the author-written draft, examples, and explanations; assist with coding and figures; retrieve relevant literature; and edit or rephrase text for clarity. All AI-assisted work was reviewed by
the authors, and all cited references were verified and added by the
authors. The authors accept full responsibility for the manuscript and
artifacts.
\end{acks}
\bibliographystyle{ACM-Reference-Format}
\bibliography{references}
\appendix
\section{Additional derivations and reproducibility}\label{sec:appendix}
\subsection{Which assumption does the result need?}\label{sec:assumption-index}
Consistency and a specified intervention are common to all results. The additional restrictions differ by target.
\begin{itemize}
\item \emph{Means and individual effects.} Known attainable outcome limits and unrestricted missing responses suffice for Theorem~\ref{thm:manski} and Proposition~\ref{prop:individual}. Equation~\eqref{eq:conediff} further bounds the slope of every response curve.
\item \emph{Missing and selected outcomes.} Equation~\eqref{eq:attr} needs random assignment and an outcome defined for everyone. Trimming in \eqref{eq:lee} requires monotone selection, a nonempty always-selected stratum, and observed selected outcomes.
\item \emph{Assignment and uptake.} Equation~\eqref{eq:odds} restricts latent assignment odds under overlap and latent exchangeability. Equation~\eqref{eq:iv} uses randomized encouragement and exclusion. The complier ratio also needs monotone uptake and a positive first stage.
\item \emph{Joint responses.} Equation~\eqref{eq:harm} allows every pairing of the identified conditional arm margins. Example~\ref{ex:registry} also assumes that the trial intervention means transport to the registry population. For combining restrictions see Section~\ref{sec:combine}.
\item \emph{Sampling.} Equation~\eqref{eq:confidence} uses i.i.d.\ units. A proof of optimality for a numerical input does not account for sampling error in that input.
\end{itemize}

\subsection{Constructing extremal response-type distributions}
Table~\ref{tab:witness} gives the two joint completions for Example~\ref{ex:tutor}. Compute the weighted mean of the last column using the observed cell counts to recover the two endpoints.
\begin{table}[htbp]
\caption{Two complete populations with identical records. Each ordered pair gives (outcome without tutoring, outcome with tutoring).}\label{tab:witness}
\centering
\begin{tabular}{lrrrr}\toprule
Observed $(D,Y)$ & Count & Lower pair & Upper pair & Group effects (lower, upper)\\\midrule
$(0,0)$ &36&$(0,0)$&$(0,1)$&$(0,+1)$\\
$(0,1)$ &24&$(1,0)$&$(1,1)$&$(-1,0)$\\
$(1,0)$ &12&$(1,0)$&$(0,0)$&$(-1,0)$\\
$(1,1)$ &28&$(1,1)$&$(0,1)$&$(0,+1)$\\\bottomrule
\end{tabular}
\end{table}

\paragraph{Linear restrictions on group means.}
Let $y_k$ be coordinate $k$ of $(i,j)$ and use the $w_{dij}$ from \eqref{eq:lp}. Positive MTS imposes, for $k=0,1$,
\[
 (1-p)\sum_{i,j}y_k w_{1ij}-p\sum_{i,j}y_k w_{0ij}\ge0.
\]
Both inequalities are linear because $p$ is observed. The program uses one nonnegative slack per inequality. MTR removes both masses on the harmed type. A cap $\delta$ also bounds each conditional-mean difference from above.

\paragraph{Verifying a population bound by a common witness at each end.}
Within each invitation arm, the pass rate under intervention $d$ is at least the observed fraction receiving $d$ and passing, and at most one minus the fraction receiving $d$ and failing. Intersect these bounds across arms. Table~\ref{tab:iv} then implies $\E[Y(1)]\in[0.44,0.74]$ and $\E[Y(0)]\in[0.32,0.52]$. Subtracting gives an outer ATE interval $[-0.08,0.42]$. The two populations in Section~\ref{sec:iv} attain these values under monotone uptake. Both remain admissible without that restriction, proving sharpness for this table.

\subsection{Reproducing the calculations}
In the \texttt{companion} directory of the ancillary files (\texttt{anc/companion} in the arXiv source), \texttt{reproduce.py} computes the endpoints and can be compared with \texttt{expected-output.txt}. For small response-type LPs it enumerates column bases and checks every constraint. A second script, \texttt{verify.py}, enumerates compatible completions and checks binomial coverage. In Example~\ref{ex:records}, suppose the registrar recovers one more treated-arm exam. A pass raises the lower ATE endpoint from $0.05$ to $0.06$ and leaves the upper endpoint at $0.35$. A failure lowers the upper endpoint to $0.34$ and leaves the lower endpoint at $0.05$.

\section{Open-source software for computing bounds}\label{sec:software}

Table~\ref{tab:software} lists six implementations. A seventh, \href{https://cran.r-project.org/package=HonestDiD}{\texttt{HonestDiD}} (R, MIT), uses event-study estimates and their covariance to assess departures from parallel trends \citep{rambachan}.

\begin{table}[htbp]
\caption{Open-source tools for causal bounds. Each name links to documentation or source.}\label{tab:software}
\centering\small\setlength{\tabcolsep}{4pt}
\begin{tabular}{@{}>{\raggedright\arraybackslash}p{.20\linewidth}>{\raggedright\arraybackslash}p{.34\linewidth}>{\raggedright\arraybackslash}p{.38\linewidth}@{}}\toprule
Software & Required problem specification & What the result means\\\midrule
\href{https://alexandercoppock.com/attrition/reference/index.html}{\texttt{attrition}} (R, GPL-3) &
Randomized arms, response indicators, outcome limits; optional follow-up sample. &
Extreme-value bounds for the ATE, trimming for always-reporters under monotone selection, or double-sampling estimates.\\[3pt]
\href{https://cran.r-project.org/package=bpbounds}{\texttt{bpbounds}} (R, GPL-3) &
Binary treatment and outcome counts by a two- or three-level instrument. &
Population ATE bounds and instrumental inequalities; two-sample option.\\[3pt]
\href{https://sachsmc.github.io/causaloptim/}{\texttt{causaloptim}} (R, MIT) &
A discrete graph, latent confounding, and a potential-outcome query. &
Symbolic bounds in observed probabilities for supported graphs and queries.\\[3pt]
\href{https://github.com/duarteguilherme/autobounds}{\texttt{autobounds}} (Python, MIT) &
Discrete graph, observed probabilities, restrictions, and query. &
SCIP bounds on the optimum and feasible values. Report the remaining gap.\\[3pt]
\href{https://dualbounds.readthedocs.io/en/latest/}{\texttt{dualbounds}} (Python, MIT) &
Outcomes, treatment, covariates, propensity or design, and target. &
Effect-variance and Lee bounds with inference. Feasible dual values bound the target.\\[3pt]
\href{https://docs.scipy.org/doc/scipy/reference/generated/scipy.optimize.linprog.html}{SciPy \texttt{linprog}} (Python, BSD-3-Clause) &
Linear objective, constraint matrices, and variable bounds. &
HiGHS solution and diagnostics for user-specified causal constraints.\\\bottomrule
\end{tabular}
\end{table}

\paragraph{Reproducing an instrumental-variable calculation.}
The \href{https://cran.r-project.org/web/packages/bpbounds/vignettes/bpbounds.html}{\texttt{bpbounds} vignette} and Example~\ref{ex:vitamin} use axes ordered as receipt, survival, assignment, with receipt varying fastest.
\begin{verbatim}
n <- array(c(74,0,11514,0,34,12,2385,9663), c(2,2,2),
           dimnames = list(x = 0:1, y = 0:1, z = 0:1))
summary(bpbounds::bpbounds(as.table(n)))
\end{verbatim}
Both \texttt{bpbounds} 0.1.8 and the 16-type LP give $[-0.194623,0.005394]$ for receipt on survival. Reversing the outcome coding reverses the sign. In SciPy, use \texttt{linprog} with objective $c$, equality matrix \texttt{A\_eq}, right-hand side \texttt{b\_eq}, nonnegative masses, and \texttt{method="highs"}. Repeat with $-c$ and negate the result for the upper endpoint. Check feasibility residuals and the primal--dual gap. The companion also checks the continuous-dose result in \eqref{eq:conediff} by optimization.

\end{document}